\documentclass{article}
\usepackage{microtype}
\usepackage{graphicx}
\usepackage{subcaption}
\usepackage{booktabs}
\usepackage{hyperref}

\usepackage[preprint]{icml2027}
\renewcommand{\today}{December 5, 2026}
\hypersetup{pdfsubject={Preprint},pdftitle={Nomenclator: Compiled Homophonic Ciphers for Confidential LLM Requests}}
\usepackage{amsmath}
\usepackage{amssymb}
\usepackage{mathtools}
\usepackage{amsthm}
\usepackage{multirow}
\usepackage{xcolor}
\usepackage{colortbl}
\usepackage[shortlabels]{enumitem}
\usepackage{tikz}
\usepackage{algorithm}
\usepackage{algorithmic}
\usepackage{xurl}  
\usepackage[capitalize,noabbrev]{cleveref}

\theoremstyle{plain}
\newtheorem{theorem}{Theorem}
\newtheorem{proposition}{Proposition}
\newtheorem{lemma}{Lemma}
\newtheorem{corollary}{Corollary}
\theoremstyle{definition}
\newtheorem{definition}{Definition}
\newtheorem{assumption}{Assumption}
\crefname{assumption}{Assumption}{Assumptions}
\Crefname{assumption}{Assumption}{Assumptions}
\theoremstyle{remark}
\newtheorem{remark}{Remark}

\newcommand{\ours}{Nomenclator}
\newcommand{\V}{\mathcal{V}}
\newcommand{\C}{\mathcal{C}}
\newcommand{\VK}{\mathcal{V}_K}

\newcommand{\defres}[2]{\expandafter\def\csname res@#1\endcsname{#2}}
\newcommand{\res}[1]{\ifcsname res@#1\endcsname\csname res@#1\endcsname\else\textbf{??}\fi}

\defres{rr-ours-q7}{88.5} 
\defres{rr-ours-q7-greedy}{88.4} 
\defres{rr-perm-q7-greedy}{98.3} 
\defres{rr-ours-q7-rp1}{88.2} 
\defres{et-delta-absmax}{3.1} 
\defres{gsm-se}{1.2} 
\defres{task-se-max}{1.7} 
\defres{x2-wc-n}{300} 
\defres{x2-six-n}{104} 
\defres{x2-oasst-n}{48} 
\defres{x2-ref-t6}{4.0} 
\defres{x2-c-t6}{4.0} 
\defres{x2-a-t6}{10.6} 
\defres{x2-b-t6}{12.0} 
\defres{x2-perm-t6}{10.2} 
\defres{x2-ref-t3}{3.3} 
\defres{x2-c-t3}{3.2} 
\defres{x2-a-t3}{8.1} 
\defres{x2-perm-t3}{8.8} 
\defres{x2-oasst-c-t3}{2.9} 
\defres{x2-oasst-perm-t3}{7.4} 
\defres{oracle-ours-req-min}{6.4} 
\defres{oracle-ours-req-max}{8.1} 
\defres{oracle-above-perm-req}{1} 
\defres{oracle-ours-3e4-min}{16.5} 
\defres{oracle-ours-3e4-max}{58.4} 
\defres{oracle-above-perm-3e4}{3} 
\defres{alienlm-mirror-gain-min}{2.3} 
\defres{alienlm-mirror-gain-max}{4.0} 
\defres{suite-gain-ours-req-max}{0.0} 
\defres{suite-gain-ours-3e4-max}{1.1} 
\defres{suite-gain-perm-3e4-min}{1.2} 
\defres{suite-gain-perm-3e4-max}{6.7} 
\defres{sweep-ours-req-open64-min}{5.0} 
\defres{sweep-ours-req-open64-max}{10.0} 
\defres{sweep-ours-req-open256-min}{13.6} 
\defres{sweep-ours-req-open256-max}{50.6} 
\defres{sweep-ours-req-rand05-min}{1.8} 
\defres{sweep-ours-req-rand05-max}{10.8} 
\defres{sweep-ours-req-rand10-min}{3.6} 
\defres{sweep-ours-req-rand10-max}{17.7} 
\defres{sweep-perm-req-open256-min}{28.4} 
\defres{sweep-perm-req-open256-max}{99.2} 
\defres{sweep-perm-req-rand10-min}{8.2} 
\defres{sweep-perm-req-rand10-max}{33.4} 
\defres{sweep-gap-max}{7.1} 
\defres{word-ours-3e4-min}{1.8} 
\defres{word-ours-3e4-max}{10.5} 
\defres{word-perm-3e4-min}{17.6} 
\defres{word-perm-3e4-max}{56.9} 
\defres{word-ratio-min}{4.2} 
\defres{leak-ours35-req-min}{11.4} 
\defres{leak-ours35-req-max}{21.1} 
\defres{ratio-perm-ours35-req-min}{2.0} 
\defres{ratio-perm-ours35-req-max}{3.7} 
\defres{oracle-ours35-req-max}{8.4} 
\defres{x14-ours-delta-max}{0.2} 
\defres{ceil-ours-t6k-min}{18} 
\defres{ceil-ours-t6k-max}{29} 
\defres{ceil-ours-t15k-max}{0.02} 
\defres{x14-perm-delta-max}{5.6} 
\defres{ceil-perm-t6k-min}{24} 
\defres{ceil-perm-t6k-max}{45} 
\defres{ceil-perm-t15k-min}{11} 
\defres{ceil-perm-t15k-max}{23} 
\defres{x16-ratio-min}{1.4} 
\defres{x16-ratio-max}{3.1} 
\defres{x16-ratio-matched-min}{3.1} 
\defres{x16-ratio-matched-max}{5.7} 
\defres{x16-ours-ca-3e4}{43.4} 
\defres{x16-ours-ca-3e4-matched}{10.6} 
\defres{x16-ours-wc-req}{9.2} 
\defres{x16-ours-wc-req-matched}{2.4} 
\defres{x16-perm-wc-req}{14.2} 
\defres{ss-ours-req-min}{1.8} 
\defres{ss-ours-req-max}{3.7} 
\defres{ss-ours-3e4-min}{2.9} 
\defres{ss-ours-3e4-max}{14.0} 
\defres{ss-perm-req-min}{6.4} 
\defres{ss-perm-req-max}{9.1} 
\defres{ss-perm-3e4-min}{17.2} 
\defres{ss-perm-3e4-max}{59.9} 
\defres{dom-vs-gen-ca-3e4-dom}{9.5} 
\defres{dom-vs-gen-ca-3e4-gen}{41.3} 
\defres{x11-n}{296} 
\defres{x11-loss}{71} 
\defres{x11-win-tie}{29} 
\defres{x11b-plain2-loss}{37} 
\defres{x11b-perm-loss}{51} 
\defres{x11b-k35-loss}{52} 
\defres{x11b-alien-loss}{83} 
\defres{x15-rr-ours-min}{88.2} 
\defres{x15-rr-ours-max}{89.4} 
\defres{x15-spread-ours}{1.2} 
\defres{x15-rr-perm-min}{98.1} 
\defres{x15-rr-perm-max}{98.5} 
\defres{x15-spread-perm}{0.5} 
\defres{x15-drift-absmax}{0.3} 
\defres{x11c-sonnet-loss-ours}{65} 
\defres{x11c-sonnet-loss-plain2}{22} 
\defres{x11c-sonnet-loss-perm}{41} 
\defres{x11c-sonnet-loss-k35}{41} 
\defres{x11c-sonnet-loss-alien}{77} 
\defres{x11c-gemini-loss-ours}{73} 
\defres{x11c-gemini-loss-plain2}{28} 
\defres{x11c-gemini-loss-perm}{49} 
\defres{x11c-gemini-loss-k35}{54} 
\defres{x11c-gemini-loss-alien}{82} 
\defres{x11c-n-min}{298} 
\defres{x11c-n-max}{299} 
\defres{reader-train-h-min}{5.1} 
\defres{reader-train-h-max}{5.5} 
\defres{gsm-sol-uncov-pct}{33.0} 
\defres{llama-num-covered}{162} 
\defres{llama-num-total}{1110} 
\defres{rr-alienlm-q7}{84.2} 
\defres{rr-alienlm-q7-greedy}{87.1} 
\defres{rr-sentinel-q7-greedy}{48.0} 
\defres{rr-learned-bij-q7}{45.3} 
\defres{rr-learned-hom-q7}{39.2} 
\defres{rr-learned-r256-bij}{66.3} 
\defres{rr-learned-r256-hom}{44.2} 
\defres{leak-ours-3e3-wildchat}{2.6} 
\defres{leak-ours-1e4-wildchat}{2.3} 
\defres{ratio-perm-ours-req-min}{2.7} 
\defres{ratio-perm-ours-req-max}{6.6} 
\defres{leak-ours-req-min}{8.6} 
\defres{leak-ours-req-max}{14.7} 
\defres{leak-perm-req-min}{25.3} 
\defres{leak-perm-req-max}{70.8} 
\defres{leak-ours-3e4-min}{13.1} 
\defres{leak-ours-3e4-max}{77.6} 
\defres{leak-perm-3e4-min}{65.6} 
\defres{leak-perm-3e4-max}{97.1} 
\defres{leak-alienlm-3e4-min}{65.3} 
\defres{leak-alienlm-3e4-max}{97.4} 
\defres{leak-alienlm-1e5-min}{29.6} 
\defres{leak-alienlm-1e5-max}{70.4} 
\defres{leak-ours-req-avg}{10.6} 
\defres{leak-perm-req-avg}{44.4} 
\defres{leak-alienlm-3e4-avg}{85.0} 
\defres{leak-keys-D-magpie}{16.6} 
\defres{leak-keys-E1-magpie}{33.9} 
\defres{leak-keys-E2-magpie}{27.7} 
\defres{leak-keys-D-dolly}{0.1} 
\defres{leak-keys-E1-dolly}{27.9} 
\defres{leak-keys-E2-dolly}{8.2} 
\defres{leak-keys-D-alpaca}{0.8} 
\defres{leak-keys-E1-alpaca}{40.5} 
\defres{leak-keys-E2-alpaca}{16.2} 
\defres{leak-keys-D-codealpaca}{0.1} 
\defres{leak-keys-E1-codealpaca}{58.3} 
\defres{leak-keys-E2-codealpaca}{40.9} 
\defres{leak-keys-D-wildchat}{0.7} 
\defres{leak-keys-E1-wildchat}{14.5} 
\defres{leak-keys-E2-wildchat}{11.4} 
\defres{leak-keys-D-oasst2}{1.3} 
\defres{leak-keys-E1-oasst2}{26.7} 
\defres{leak-keys-E2-oasst2}{17.1} 
\defres{leak-alienlm-o1}{1.27} 
\defres{gsm-trunc-plain}{24} 
\defres{gsm-trunc-perm}{29} 
\defres{gsm-trunc-ours}{32} 
\defres{rr-custext-e10}{78.9} 
\defres{kept-spread-max}{2.6} 
\defres{grid-ours-min}{77.3} 
\defres{grid-ours-max}{89.4} 
\defres{abl-rr-full}{88.5} 
\defres{abl-rr-nosp}{65.3} 
\defres{abl-rr-nobias}{85.7} 
\defres{abl-rr-perm}{98.4} 
\defres{abl-leak-full}{3.13} 
\defres{abl-leak-perm}{9.08} 
\defres{kcurve-rr-35k}{97.5} 
\defres{f5-gap-max}{0.9} 
\defres{leak-ours-cto-max}{0.05} 
\defres{leak-perm-cto-max}{0.17} 
\defres{rr-domtab-min}{85.1} 
\defres{rr-domtab-max}{90.8} 
\defres{key-compile-s}{0.061} 
\defres{adapter-kb}{469} 
\defres{mixed-decode-pct}{100.2} 
\defres{install-index-ms}{2.7} 
\defres{wire-min}{1.02} 
\defres{wire-max}{1.13} 
\defres{rt-texts}{97{,}759} 
\defres{rt-cipher-failures}{0} 
\defres{rt-nfc}{14} 
\defres{k-main}{15{,}000} 
\defres{spelled-share}{3.6} 
\defres{n-models}{8} 
\defres{n-families}{4} 

\icmltitlerunning{Nomenclator: Compiled Homophonic Ciphers for Confidential LLM Requests}

\begin{document}

\twocolumn[
  \icmltitle{Nomenclator: Compiled Homophonic Ciphers for Confidential LLM Requests}
  \begin{icmlauthorlist}
  \icmlauthor{Yan Lin}{ncl}
  \icmlauthor{Daizong Liu}{whu}
  \icmlauthor{Zhongliang Guo}{abdn}
\end{icmlauthorlist}
\icmlaffiliation{ncl}{School of Computing, Newcastle University, Newcastle upon Tyne, United Kingdom (\texttt{y.lin64@ncl.ac.uk}).\par}
\icmlaffiliation{whu}{Institute for Math \& AI, Wuhan University, Wuhan, China (\texttt{daizongliu1996@gmail.com}).\par}
\icmlaffiliation{abdn}{School of Natural and Computing Sciences, University of Aberdeen, Aberdeen, United Kingdom}
\icmlcorrespondingauthor{Zhongliang Guo}{\nolinkurl{guo_zhongliang@hotmail.com}}

  \icmlkeywords{Machine Learning, Privacy, Large Language Models, Confidential Inference, Ciphers}
  \vskip 0.3in
]

\printAffiliationsAndNotice{}

\begin{abstract}
Requests to hosted LLM APIs become plaintext once TLS terminates, in the relays, gateways, logs and caches that serve them. Where the endpoint decrypts, encrypting requests to it suffices. We study endpoints that host a customized model but run no client code, where the goal is a per-user, ideally per-request cipher the model reads directly. Vocabulary obfuscation offers one, yet every permutation key leaks content to observers that read code statistics, leakage grows with a key's traffic, and each key needs training or a model transform, so keys live long. \ours{} gives each frequent word many codes and compiles the key into the model's token tables, so it reads and writes ciphertext with no training and every request can carry its own key. We prove that, under stated serving conditions, a per-request key shows any observer only lengths, framing and which codes repeat. Under the same attacks, including an adaptive one that trains a decoder on the observer's own encryptions, \ours{} leaks less than AlienLM at the same key lifetime, far less with per-request keys, also end to end in one serving system with real responses. It keeps most of the plaintext utility across families and sizes.
\end{abstract}

\section{Introduction}
\label{sec:intro}

While real user requests to hosted large language model (LLM) APIs carry personal and sensitive content~\citep{zhao2024wildchat}, Transport Layer Security (TLS) terminates at interception middleboxes, gateways and LLM routers that process, log and cache these requests in plaintext~\citep{durumeric2017https,liu2026router,lin2026gatescope}. Cloudflare's AI Gateway logs prompts by default~\citep{cloudflare2026aigatewaylogs}, and one inline security cloud processed 536.5 billion AI and ML transactions in 2024~\citep{zscaler2025aisecurity}. This paper pursues a cipher of the user's own, ideally a fresh one per request, that the hosted model reads directly. Where the inference endpoint can decrypt, encrypting each request to it achieves this~\citep{rfc9458,applepcc2024,azureci2024}. We study endpoints that run no client code but load a client's weights: a customized model imported, with one key per user~\citep{bedrockcmi2026}, or per-request adapter routing~\citep{sheng2024slora,chen2024punica} extended to index maps, with one key per request.

\begin{figure*}[t]
\centering
\includegraphics[width=\textwidth,height=0.239\textwidth,keepaspectratio]{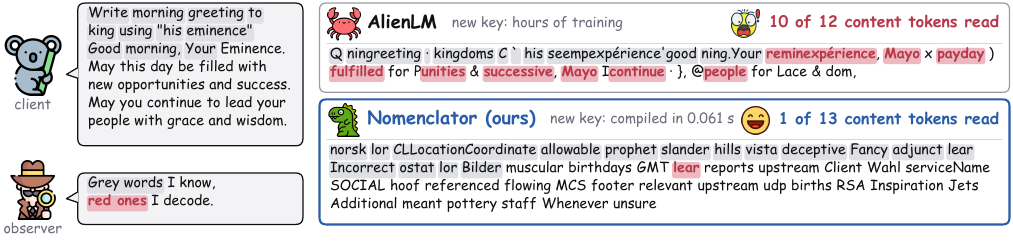}
\caption{\textbf{With a key of its own, this request gives the observer little, and under AlienLM's long-lived key it gives away much more.} One real OASST2 test request~\citep{kopf2023oasst}, the first of moderate length in the test traffic. AlienLM's released key after it has carried $3{\times}10^4$ tokens, against \ours{} with a key compiled for this request alone, under the same attacks, including the adaptive one. Openers shaded, recovered content tokens highlighted. Each card gives this request's recovered share and the cost of a new key.}
\label{fig:teaser}
\end{figure*}

Homomorphic encryption (HE), secure multi-party computation (MPC) and trusted execution environments (TEEs) add orders of magnitude in latency or need special hardware~\citep{iron2022,bolt2024,bumblebee2025,nexus2025,chrapek2025}, and text sanitization leaves much of the text readable~\citep{santext2021,custext2023}. Vocabulary obfuscation~\citep{sentinellm2024,obfuslm2025,aloepri2026,twist2026,alienlm2026} permutes the vocabulary, but the wire carries a permutation of the plaintext, which an observer with a language-model prior deciphers. An adaptive observer, which trains a decoder on its own encryptions, deciphers further, reading more as a key's traffic grows. Vocabulary permutation is deterministic encryption, which frequency attacks break on encrypted databases~\citep{naveed2015inference,grubbs2017ore}, and \ours{} brings their countermeasure, several ciphertexts per value~\citep{lacharite2018fse,grubbs2020pancake}, to LLM tokens. Every permutation preserves word statistics, so no key construction lowers the leakage (\Cref{sec:revisit}), and since keys need training or a transform, they stay long-lived. As \Cref{fig:teaser} shows, an observer reads much of a real request under AlienLM's long-lived key and little under a key compiled for that request.

An ideal method should therefore satisfy three requirements:
\begin{enumerate}[label=(\roman*)]
\item Flatten the per-word statistics a permutation exposes.
\item Stay readable by the provider's model at about its token cost. Character-level ciphers miss this, and a permutation sent as text breaks because decoded tokens re-tokenize across boundaries.
\item Make a new key cost only a recompile, with no training, so that every user and request can have its own key.
\end{enumerate}

Instead of relabelling every word with one secret code, \ours{} gives each frequent word many codes in proportion to its frequency and compiles them into the model's token tables (\Cref{sec:method}). Homophones flatten the code statistics a permutation exposes, and the public table follows the traffic's domain~(i). Codes are space-prefixed letter tokens that re-tokenize to themselves, rare words spelled from covered pieces~(ii). Every code's input and output rows copy its word's, plus an output bias of minus the log of its code count, so the compiled model reads ciphertext as plaintext on covered words, and a new key compiles in a fraction of a second~(iii). Permutation keys are interchangeable to label-equivariant observers (\Cref{sec:revisit}), compilation is exact (\Cref{sec:compile}), and a per-request key reveals only which codes repeat (\Cref{sec:perrequest}).

In summary, our main contributions are as follows:
\begin{itemize}
\item We revisit vocabulary obfuscation and show that no permutation key construction lowers its leakage to observers that read code statistics, and that the leakage grows with the traffic a key carries.
\item We propose \ours{}, a homophonic cipher that a hosted LLM reads and writes directly: frequency-proportional codes flatten the statistics a permutation exposes, and the key is compiled into the model's token tables in a fraction of a second, so every user and request can have its own key.
\item We prove what a per-request key reveals under stated serving conditions, the code-equality pattern of the request and its response, and analyze why permutation keys are interchangeable, why compilation is exact, and what known plaintext reveals under homophones.
\item Under the same attacks, including an adaptive attack that trains a decoder on the observer's own encryptions, \ours{} leaks less than AlienLM at the same key lifetime on every corpus, and per-request keys cut its leakage several fold below a per-request permutation, at a utility above AlienLM's, also on real responses served end to end.
\end{itemize}

\section{Related Work}
\label{sec:related}

\noindent\textbf{Cryptographic and hardware protection.} HE and MPC protocols~\citep{iron2022,bolt2024} and TEEs~\citep{confidentialprompting2024,obfuscatune2024,chrapek2025,li2026tdxlora,talaria2026} protect inference but run orders of magnitude slower or need trusted hardware. \ours{} targets the endpoint tier that hosts a customized model but cannot decrypt (\Cref{sec:problem}).

\noindent\textbf{Text sanitization and prompt obfuscation.} Text sanitizers replace or perturb selected words~\citep{santext2021,custext2023,inferdpt2025,emojiprompt2025} or add decoy requests~\citep{sharedrequest2026}, and split models send embeddings from a partial local model~\citep{textobfuscator2023,splitdenoise2024,noir2026}. Word replacements leave unreplaced text readable, with utility falling as protection rises. \ours{} replaces every token with codes the model reads, so no plaintext word travels on the wire.

\noindent\textbf{Vocabulary obfuscation.} SentinelLMs~\citep{sentinellm2024}, ObfusLM~\citep{obfuslm2025}, AloePri~\citep{aloepri2026}, TWIST~\citep{twist2026}, Equivariant Encryption~\citep{equivariantenc2025} and AlienLM~\citep{alienlm2026} permute the vocabulary, all sending a permutation under one long-lived key (\Cref{sec:revisit}). AloePri and TWIST build each key by transforming all weights, and the wire still carries a permutation. Attacks on permuted hidden states and obfuscated embeddings, and related defenses, are in \Cref{app:related}. \ours{} is the first to change the cipher family from a permutation to homophones and rotate keys by recompiling the token tables, the model's layers unchanged.

\noindent\textbf{Decipherment and homophonic ciphers.} Substitution and homophonic ciphers were deciphered with hidden Markov models (HMMs)~\citep{knight2006}, beam search~\citep{nuhn2013beam}, context models~\citep{ravi2011zodiac,nuhn2014homophonic} and neural methods~\citep{lstmhomophonic2026}. Learned cryptanalysis trains neural decoders on encryptions under fresh keys~\citep{gohr2019speck}, and a defense must be judged against adaptive attacks that know it~\citep{carlini2019evaluating,tramer2020adaptive}, which is how we build our strongest observer. We take our observer from this line (further work in \Cref{app:related}) and turn homophones into a cipher a hosted model reads at a recompile per key.

\section{Problem Formulation and Threat Model}
\label{sec:problem}

\noindent\textbf{Cipher interface.} Let $\V$ be the provider tokenizer's vocabulary, whose elements are types, and $\C \subset \V$ the code space. A key $k$ maps each covered type $x$ (\Cref{sec:allocation}) to a disjoint code set $H_k(x) \subseteq \C$, $h(x) = |H_k(x)|$. Encryption $\mathrm{Enc}_k$ replaces each occurrence by a code drawn uniformly from $H_k(x)$, and decryption maps each code to its type. A permutation sets $h \equiv 1$, whereas a homophonic key gives a type several codes.

\noindent\textbf{Threat model.} A request travels through relays, gateways, logs and caches to the endpoint, and every party on this path but the client and the endpoint is a passive observer. Unlike prior vocabulary obfuscation, which counts the provider among observers~\citep{obfuslm2025,alienlm2026}, the endpoint holds the key and reads plaintext through its compiled tables. By Kerckhoffs' principle~\citep{kerckhoffs1883}, the observer knows the method and the public tables but not the key, and sees every request and response. Since the method and the tables are public, the observer is adaptive~\citep{tramer2020adaptive}: it encrypts text of its choice under keys it draws itself and trains models on the result (\Cref{app:attacks}). It holds a public corpus from the traffic's domain and may know some plaintext: the first tokens of every request (openers) or a random share of positions. Keys travel on the deployment channel, unseen by observers. A deployment encrypts template text, keeping utility tables plain (\Cref{app:algorithms}), and the endpoint returns codes, not log-probabilities, so each response reveals no more than its conversation's code-equality pattern (part~(c) of \Cref{thm:leakage} in \Cref{app:leakage}). Length, timing and metadata side channels~\citep{weiss2024keylogging,mcdonald2025whisper}, the endpoint and active observers are out of scope, but observers see exact token counts and code repetitions.

\noindent\textbf{Metrics.} Content tokens are those outside the 300 most frequent types of the observer's public corpus, ranked after spelling for a cipher that spells (\Cref{app:attacks}). Given plaintext $x = (x_1, \dots, x_N)$ under one key and known positions $S$ (openers or a random share at rate $q$), let $\mathcal{U}$ be the content positions outside $S$. Leakage is the share an observer $A$ decodes correctly, in expectation over keys and codes,
\[
  R \;=\; \mathbb{E}\Big[\tfrac{1}{|\mathcal{U}|} \textstyle\sum_{t \in \mathcal{U}} \mathbb{1}\{A(\mathrm{Enc}_k(x), S)_t = x_t\}\Big],
\]
reported for the strongest of our attacks, the maximum over the standard suite and the adaptive attack (\Cref{sec:setup,app:attacks}). Over a corpus the share pools all requests, averaged over key seeds. A key carries $N$ tokens on the wire, from one request to many. Utility is the relative retention (RR), the mean ciphertext score divided by the plaintext model's. Per-key cost is fine-tuning or compilation.

\noindent\textbf{Endpoint tiers.} (a)~An endpoint that decrypts should receive each request encrypted to it, hiding everything but length. (b)~An endpoint that runs no client code but loads per-key tables, and decodes by sampling, is the setting of \ours{}. A model import holds one key per user and rotates it by importing again, while serving that routes adapters per request~\citep{sheng2024slora,chen2024punica} would hold one key per request once it also applies index maps, and \ours{}'s adapter, an index map and a bias, is smaller than a LoRA adapter and runs no code. (c)~An endpoint offering only fine-tuning needs a learned reader trained for each key (\Cref{sec:rotation}). A static token table gives every code fixed rows, so exact reproduction requires one type per code, as homophonic codes do, and no position-dependent reader fits such a table.

\section{Revisiting Vocabulary Obfuscation}
\label{sec:revisit}

\begin{figure*}[t]
\centering
\includegraphics[width=\textwidth,height=0.26\textwidth,keepaspectratio]{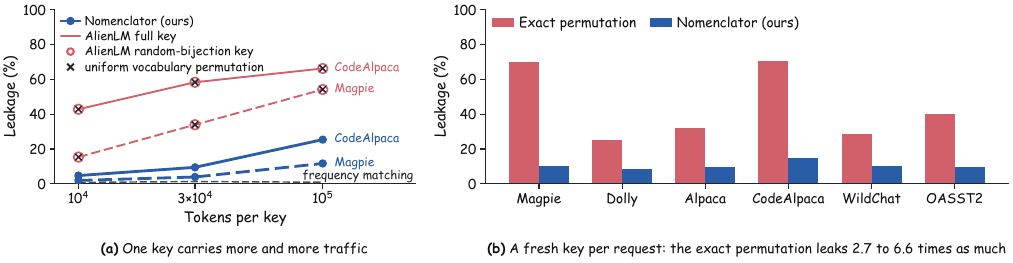}
\caption{\textbf{Every permutation key leaks alike and more with traffic.} (a) One key over more traffic under D with known openers: AlienLM's two released keys and a uniform permutation coincide, above \ours{}. (b) A fresh key per request, under all attacks.}
\label{fig:revisit}
\end{figure*}

We first revisit vocabulary obfuscation. Each method maps tokens to images under a secret permutation, and the adapted model reads them, protection resting on the key.

\subsection{Key Irrelevance for Statistical Observers}\label{sec:keyirrelevance}

A permutation preserves every type's frequency and context. An observer that reads statistics, not code names, treats all keys alike:

\begin{definition}[Label-equivariant observer]\label{def:equivariant}
An observer $A$ maps a code stream $y$ and a set $S$ of known positions with their plaintext types to a guess of the plaintext.
It is \emph{label-equivariant} if $A(\tau(y), S) = A(y, S)$ for every permutation $\tau$ of the codes, where $\tau$ acts on every
code of $y$ and the known positions keep their plaintext types.
\end{definition}

Two permutation keys differ by a code relabeling, so a label-equivariant observer reads the same plaintext from both:

\begin{proposition}[Key irrelevance]\label{prop:key}
Let every key $k$ of a cipher family be a bijection $\sigma_k$ from the covered types onto the codes. For any two keys $k_1, k_2$,
every plaintext $x$ and every known set $S$, a label-equivariant observer outputs the same guess on $\mathrm{Enc}_{k_1}(x)$ and on
$\mathrm{Enc}_{k_2}(x)$. Hence, against every label-equivariant observer, the leakage of a bijection family does not depend on which key is drawn.
\end{proposition}

All proofs are in \Cref{app:proofs,app:leakage}. \Cref{prop:key} moves the question from the key to the cipher family, and extra structure in a key can help the observer.
When every key of the family is an involution of the vocabulary, a known position whose type $x$ travels as the code $c$ also reveals that the code $x$ stands for the type $c$, so known positions reveal up to twice as many pairs (\Cref{cor:involution}).
The mirror variants of \Cref{cor:involution} read a code label as a plaintext type, so they are not label-equivariant and fall outside \Cref{prop:key}.

We attack three keys at $3\times10^4$ tokens per key on six corpora: AlienLM's full key~\citep{alienlm2026} (an involution), its random-bijection key (SentinelLM in \Cref{tab:main}) and a uniform permutation. Attacks are HMM decipherment with a language-model prior from ciphertext alone~(D), with 16 openers~(D+E1) or 1\% of positions known~(D+E2), each with look-up and, on involution keys, mirror variants, and a trigram lattice decoder~(D3) (\Cref{app:attacks}). Under each attack the three keys give identical leakage on every corpus (D+E1 in \Cref{fig:revisit}, left, all in \Cref{app:proofs}), confirming \Cref{prop:key}. Mirror variants on AlienLM's full key add \res{alienlm-mirror-gain-min} to \res{alienlm-mirror-gain-max} points over the best non-mirror attack (\Cref{app:attacks}).

\subsection{Leakage versus Traffic per Key}\label{sec:traffic}

Since no key construction lowers leakage at equal traffic, leakage depends on how much traffic a key carries, and fine-tuned keys carry a lot. Leakage rises with traffic on AlienLM's full key~\citep{alienlm2026} from $10^4$ to $10^5$ tokens per key (\Cref{fig:revisit}, left). Under the D suite it decodes \res{leak-alienlm-1e5-min}\% to \res{leak-alienlm-1e5-max}\% at $10^5$. Frequency matching, AlienLM's evaluation attack, decodes at most \res{leak-alienlm-o1}\% up to $10^5$ tokens.

\subsection{Rotating Permutation Keys per Request}\label{sec:rotation}

Does a fresh key per request rescue a permutation? Key compilation (\Cref{sec:method}) applies to permutations, so we compile the exact code-space permutation of \Cref{tab:main} with a fresh key per request.

The permutation still leaks \res{leak-perm-req-min}\% to \res{leak-perm-req-max}\% on all six corpora (\Cref{fig:revisit}, right), because every repeat of a type repeats its code (\Cref{thm:leakage}). Homophones would hide this repetition, but one-epoch low-rank adaptation (LoRA)~\citep{hu2022lora} readers of rank 64 on Qwen2.5-7B fall short: RR \res{rr-learned-hom-q7}\% for the homophonic reader against \res{rr-learned-bij-q7}\% for the permutation reader (\Cref{app:protocol}). A LoRA reader takes \res{reader-train-h-min} to \res{reader-train-h-max} GPU-hours per key, ruling out per-request keys.

Protection needs a cipher that flattens code statistics and a reader that costs only a recompile, which \Cref{sec:method} builds.

\section{\ours{}}
\label{sec:method}

\begin{figure*}[t]
\centering
\includegraphics[width=\textwidth,height=0.314\textwidth,keepaspectratio]{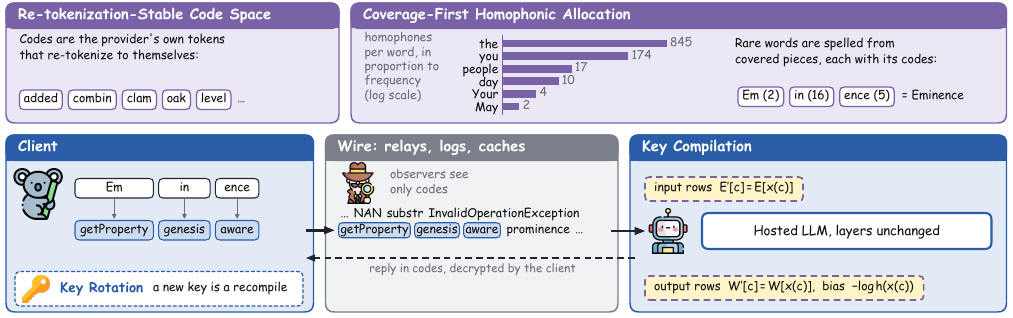}
\caption{\textbf{Method overview: the client spells and encrypts, the wire carries codes, and the compiled adapter maps codes to their type's rows.} On a real OASST2 request~\citep{kopf2023oasst}, the client first spells uncovered words into covered pieces and draws one code per occurrence under the current key. Relays, logs and caches see only codes. The compiled adapter gives every code its type's input and output rows and the bias $-\log h$, and the reply returns in codes that the client decrypts.}
\label{fig:method}
\end{figure*}

\ours{} flattens the code frequencies a permutation exposes with homophones and compiles the key into the model's token tables, so a new key costs no training and keys rotate as often as the endpoint reloads its tables. Homophones need a many-to-one reader that no weight permutation expresses (\Cref{sec:rotation}). Four components carry the design: a stable code space, coverage-first homophonic allocation with spelling, compilation and rotation (\Cref{fig:method}). The first two are public and fixed for a deployment, and the last two act on each key.

\subsection{Re-tokenization-Stable Code Space}\label{sec:codespace}

Codes are space-prefixed ASCII-letter tokens that re-tokenize to themselves, forming, after four public escape tokens, which precede a code in an escape pair, are set aside, the code space $\C$ with budget $B = |\C|$ (\Cref{app:algorithms}).

\subsection{Coverage-First Homophonic Allocation}\label{sec:allocation}

A public table $T$ from the traffic's domain sets the allocation. The $K$ most frequent types of $T$ and all single-byte tokens each receive one code, forming the covered types $\VK$, and the remaining codes go to extra homophones in proportion to frequency in spelled text, with largest-remainder rounding. Every uncovered type $x$ is spelled as the fewest covered pieces whose bytes concatenate to $x$, each under its own codes. The allocation $h$ is public, and a key $k$ decides only which codes form each $H_k(x)$ (\Cref{app:algorithms}).

Without spelling, an uncovered type travels as an escape pair that the model reads less reliably (\Cref{sec:ablation}), and higher $K$ covers more types but fewer extra homophones.

\begin{proposition}[Flattening]\label{prop:flat}
Let $p$ be the distribution of the covered types in spelled text, estimated from the public table with add-one smoothing (\Cref{app:algorithms}), and let every covered type $x$ receive $h(x) = 1 + e(x)$ codes, where $e(x)$ is the largest-remainder rounding of $(B - |\VK|)\,p(x)$. If every occurrence of $x$ draws its code uniformly from $H_k(x)$, every code $c \in H_k(x)$ occurs with probability $\pi(c) = p(x)/h(x) < 1/(B - |\VK|)$ in spelled traffic that follows $p$, whereas a permutation has $\max_c \pi(c) = \max_x p(x)$. In spelled traffic that follows another distribution $p'$, the bound becomes $\pi(c) < \frac{p'(x)}{p(x)} \cdot \frac{1}{B - |\VK|}$.
\end{proposition}

\Cref{prop:flat} caps every code's rate, more tightly when the table matches the traffic's domain, and $K$ follows a rule on development slices (\Cref{app:provenance}).

\subsection{Key Compilation}\label{sec:compile}

For every code $c$ of type $x$, a compiled adapter sets $c$'s rows to $x$'s and adds an output bias of $-\log h(x)$, masking non-code outputs except special and added tokens. The bias splits a type's probability evenly among its codes. Compilation is exact on the spelled request.

\begin{proposition}[Exact compilation]\label{prop:compile}
Let the plaintext model have input rows $E$, output rows $W$ and logits $W\boldsymbol{\phi}_t$ for hidden state $\boldsymbol{\phi}_t$. The
compiled model sets $E'[c] = E[x(c)]$, $W'[c] = W[x(c)]$ and $b[c] = -\log h(x(c))$ for every code $c$, and
$-\infty$ for every other output except the special and added tokens, which keep their own rows with $h = 1$ and form their own code sets $H_k(u) = \{u\}$. Write $\VK^{+}$ for $\VK$ together with these tokens. For a plaintext $x_{1:t}$ of types in $\VK^{+}$ and any encryption
$y_{1:t}$ with $y_i \in H_k(x_i)$, (a) every hidden state of the compiled model on $y_{1:t}$ equals that of the
plaintext model on $x_{1:t}$, and (b) for every $v \in \VK^{+}$,
\[
  \textstyle\sum_{c \in H_k(v)} P'(c \mid y_{1:t}) \;=\; P(v \mid x_{1:t}) \,/\, P(\VK^{+} \mid x_{1:t}).
\]
\end{proposition}

The compiled model matches the plaintext model's hidden states on the spelled request~(a), and a code sampled at temperature~1 has its type distributed as the plaintext model's next token renormalized over covered types~(b). The adapter is an index map and a bias vector (\res{adapter-kb}~KB), and under the general table decryption matches the tokenizer's round trip on all \res{rt-texts} Qwen2.5 test texts (\Cref{app:algorithms}). Compiled into token tables, a permutation also rotates per request, but a one-to-many code lowers leakage at every rotation rate tested (\Cref{tab:main,tab:app-security}).

\subsection{Key Rotation}\label{sec:perrequest}

Flat statistics resist the ciphertext-only attacks of \Cref{app:attacks}, but a known occurrence reveals its code, and the observer looks it up wherever it reappears. Under homophones one occurrence reveals only one of $h(x)$ codes, and \Cref{prop:lookup} gives the look-up probability.

\begin{proposition}[Look-up share]\label{prop:lookup}
Let a type $x$ occur $n_x$ times under one key, let every position be known to the observer independently with probability $q$,
and let the observer decode an unknown occurrence when its code was seen at a known position. Each unknown occurrence of $x$ is decoded this way with probability $r_x = 1 - (1 - q/h(x))^{n_x - 1}$, so the expected number of decoded occurrences of $x$ is $r_x$ times the expected number of its unknown occurrences.
\end{proposition}

Since $r_x$ grows with traffic per key, keys should rotate, redrawing only the code assignment (\Cref{app:algorithms}). In deployment the client shares one secret seed with the endpoint once and derives each request's key from it with a pseudorandom function, so no key travels with a request (\Cref{app:leakage}).

\begin{theorem}[Per-request leakage]\label{thm:leakage}
Let each request's key be uniform over the $B$-code assignments with counts $h$, every occurrence drawing its code uniformly and independently from its type's codes, key and draws fresh per request, independent of the request and observer's knowledge.
If the client encrypts template text and the endpoint samples exactly, with fresh secret coins, bit-identical logits within each type, no truncation, penalty, returned log-probabilities, stop strings or logit biases reading codes (\Cref{ass:resp}), then for any prior and side information any observer's view, even unbounded and choosing requests adaptively, is simulated exactly, in the sense of searchable encryption~\citep{curtmola2006sse}, from the frame (special and added tokens, message boundaries and API metadata), the spelled lengths and the code-equality pattern of each request with its response.
Given the plaintext, the pattern splits each type's $n_v$ occurrences by independent uniform labels from $h(v)$ values, reducing to the type-equality pattern when $h \equiv 1$.
\end{theorem}

Under a uniform key the posterior reads the codes only through their pattern, so on average no observer beats the best label-equivariant one (\Cref{cor:bayes}), and a Bayes-optimal observer told the true groups bounds every observer of \ours{} (\Cref{cor:oracle}).
The theorem names the leakage, not its size: the pattern alone can carry meaning, as lexinvariant language models show~\citep{huang2023lexinvariant}, and how much it reveals is what the attacks of \Cref{app:attacks} measure.
Per request, a homophonic key decodes a later occurrence of a known type $x$ by look-up with probability at most $\ell_x/h(x)$, $\ell_x$ its known occurrences there, where a permutation decodes all (\Cref{cor:perrequest}).

\section{Experiments}
\label{sec:experiments}

\begin{table}[t]
\centering
\caption{\textbf{Key cost and serving speed of the compiled model.} Qwen2.5-7B-Instruct on one GH200. Plain and compiled decoding in interleaved runs. The batch of 16 sends each request under its own key through a per-request index map (1{,}024-token prompts, 256 new tokens).}
\label{tab:efficiency}
\footnotesize
\setlength{\tabcolsep}{3pt}
\begin{tabular}{lr}
\toprule
\textbf{Quantity} & \textbf{Value} \\
\midrule
Public table count, once (s) & 238 \\
Key allocation (s) & 0.45 \\
Key compilation (s) & 0.061 \\
Adapter per key (KB) & 469 \\
Code rows per key, weights only (MB) & 596 \\
Key install from disk, index map (ms) & 2.7 \\
Key install from disk, code rows (ms) & 123 \\
Ciphertext tokens per plaintext token & 1.02 to 1.13 \\
Decode tokens/s, batch 1, plain & 35.2 \\
Decode tokens/s, batch 1, compiled & 35.0 \\
Decode tokens/s, batch of 16, plain & 592.9 \\
Decode tokens/s, batch of 16 under 16 keys & 593.9 \\
\bottomrule
\end{tabular}
\end{table}

\begin{table*}[t]
\centering
\caption{\textbf{\ours{} leaks least in every setting, and with a key per request, which only compilation makes affordable, it leaks a fraction of AlienLM.} RR: mean score over seven tasks relative to the plain Qwen2.5-7B. Leakage: share of unknown content tokens that the strongest of our attacks recovers, mean of three key seeds or the single released key. Avg.: mean over the six corpora. Sanitizer leakage counts tokens sent unchanged. The exact permutation is the noise-free core of ObfusLM and AloePri, compiled by our method, and SentinelLM is AlienLM's released checkpoint of it. Best in bold, second underlined, per lifetime.}
\label{tab:main}
\providecolor{oursbg}{HTML}{E2EAF6}\providecolor{groupbg}{HTML}{EDEEF1}
\footnotesize
\setlength{\tabcolsep}{3.5pt}
\begin{tabular}{llrrrrrrrrl}
\toprule
 & & & \multicolumn{7}{c}{\textbf{Leakage (\%)} $\downarrow$} & \\
\cmidrule(lr){4-10}
\textbf{Method} & \textbf{Key} & \textbf{RR} $\uparrow$ & \textbf{Magpie} & \textbf{Dolly} & \textbf{Alpaca} & \textbf{CodeAlp.} & \textbf{WildChat} & \textbf{OASST2} & \textbf{Avg.} & \textbf{Setup} \\
\midrule
\textit{Plain model} & none & 100.0 & 100.0 & 100.0 & 100.0 & 100.0 & 100.0 & 100.0 & 100.0 & none \\
\midrule
\rowcolor{groupbg}\multicolumn{11}{c}{\textit{Text sanitization}} \\
SanText ($\epsilon{=}24$) & per token & 74.3 & 86.3 & 85.7 & 86.4 & 87.6 & 85.5 & 86.4 & 86.3 & none \\
CusText ($\epsilon{=}10$) & per token & 78.9 & 83.9 & 84.0 & 83.7 & 82.8 & 83.6 & 83.7 & 83.6 & none \\
\midrule
\rowcolor{groupbg}\multicolumn{11}{c}{\textit{Key per request}} \\
Exact permutation & key per request & 98.4 & 69.7 & 25.3 & 31.8 & 70.8 & 28.4 & 40.2 & 44.4 & compile \\
\textbf{\ours{}} & key per request & 88.5 & \textbf{10.5} & \textbf{8.6} & \textbf{9.8} & \textbf{14.7} & \textbf{10.4} & \textbf{9.8} & \textbf{10.6} & compile \\
\textbf{\ours{}}, $K{=}35{,}000$ & key per request & 97.5 & \underline{18.8} & \underline{11.4} & \underline{13.8} & \underline{21.1} & \underline{14.3} & \underline{14.1} & \underline{15.6} & compile \\
\midrule
\rowcolor{groupbg}\multicolumn{11}{c}{\textit{Same key lifetime, $3{\times}10^4$ tokens}} \\
SentinelLM & one key, $3{\times}10^4$ & 45.2 & 97.4 & 78.7 & 88.2 & 96.2 & 65.3 & 84.7 & 85.1 & fine-tune \\
AlienLM (released) & one key, $3{\times}10^4$ & 84.2 & 97.4 & 78.5 & 88.2 & 96.2 & 65.3 & 84.6 & 85.0 & fine-tune \\
Exact permutation & one key, $3{\times}10^4$ & 98.4 & 97.1 & 77.7 & 88.6 & 95.7 & 65.6 & 87.3 & 85.3 & compile \\
\textbf{\ours{}} & one key, $3{\times}10^4$ & 88.5 & \textbf{48.7} & \textbf{27.8} & \textbf{52.3} & \textbf{77.6} & \textbf{13.1} & \textbf{42.2} & \textbf{43.6} & compile \\
\textbf{\ours{}}, $K{=}35{,}000$ & one key, $3{\times}10^4$ & 97.5 & \underline{92.0} & \underline{60.8} & \underline{80.8} & \underline{93.0} & \underline{42.6} & \underline{74.4} & \underline{73.9} & compile \\
\bottomrule
\end{tabular}
\end{table*}

\subsection{Setup}\label{sec:setup}

\noindent\textbf{Models and utility.} We evaluate \res{n-models} instruction models from \res{n-families} families (3.8B to 14B)~\citep{yang2025qwen3,microsoft2025phi4mini,qwen2024qwen25,olmo2025olmo2,llama2024llama3,abdin2024phi4} on seven tasks~\citep{hendrycks2021mmlu,clark2018arc,zellers2019hellaswag,sakaguchi2020winogrande,lin2022truthfulqa,cobbe2021gsm8k} as AlienLM reports~\citep{alienlm2026}, in the lm-eval 0.4.7 chat protocol~\citep{gao2024lmeval} (\Cref{app:protocol}). \ours{} uses $K = \res{k-main}$ on the Qwen tokenizers, scaling with $B$ on others (\Cref{app:provenance}), with the general table for benchmarks and each corpus's public half for its requests (the general table for Magpie). RR varies by at most \res{x15-spread-ours} points across three keys on Qwen2.5-7B (\Cref{app:algorithms}), so the tables report one key.

\noindent\textbf{Security.} Leakage is measured on six corpora: WildChat~\citep{zhao2024wildchat} (real users), OASST2~\citep{kopf2023oasst} and Dolly-15k~\citep{conover2023dolly} (human written), Alpaca~\citep{taori2023alpaca}, CodeAlpaca~\citep{chaudhary2023codealpaca} and Magpie~\citep{xu2025magpie} (synthetic). The standard suite is D, D3, merge observers that group codes by context before D, and an LLM decoder, a beam search scored by Qwen2.5-7B, each with known-plaintext settings and mirror variants on involution keys. The adaptive attack trains an 8B decoder on the observer's public text encrypted under fresh keys of each key-based scheme~\citep{gohr2019speck} to predict each code's type from the pattern of codes around it, and runs alone and combined with D or the LLM decoder, with the same training budget for every scheme (\Cref{app:attacks}). Leakage is the maximum over all of them at the settings of \Cref{tab:main}, averaged over key seeds, and other analyses use the D suite (D, D+E1, D+E2) unless stated.

\begin{figure}[t]
\centering
\includegraphics[width=\columnwidth,height=0.742\columnwidth,keepaspectratio]{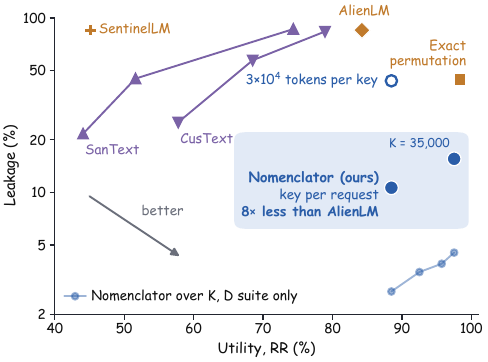}
\caption{\textbf{\ours{} with a key per request leaks least at high utility.} Mean leakage over the six test corpora (log scale) against RR on Qwen2.5-7B, the tint marking \ours{} with a key per request. SanText and CusText trace curves over $\epsilon$. SentinelLM, AlienLM and the open circle carry $3{\times}10^4$ tokens per key, the filled points one key per request. The lighter curve traces \ours{} over $K$ under the D suite.}
\label{fig:tradeoff}
\end{figure}

\noindent\textbf{Baselines.} SanText~\citep{santext2021} and CusText~\citep{custext2023}, reimplemented on the model's tokens (\Cref{app:sanitizers}), appear in \Cref{tab:main,fig:tradeoff}. From vocabulary obfuscation we take AlienLM's released Qwen2.5-7B~\citep{alienlm2026} and its SentinelLM checkpoint~\citep{sentinellm2024} at $3\times10^4$ tokens per key, and the exact code-space permutation, the noise-free core of ObfusLM~\citep{obfuslm2025} and AloePri~\citep{aloepri2026}, compiled by our method. Selection rules read development slices (\Cref{app:provenance}). Every AlienLM and SentinelLM number is our measurement of the released checkpoints under our protocol.

\subsection{Main Results}\label{sec:main}
\begin{table}[t]
\centering
\caption{\textbf{End to end in one serving system, \ours{} leaks a fifth of the permutation at about the plain model's latency.} Qwen2.5-7B generates the responses to 300 test requests per corpus with an encrypted chat template, exact sampling and a fresh key per request, and all our attacks read the requests with their responses. Times are medians per request.}
\label{tab:x19}
\providecolor{oursbg}{HTML}{E2EAF6}\providecolor{groupbg}{HTML}{EDEEF1}
\scriptsize
\setlength{\tabcolsep}{2pt}
\begin{tabular}{lrrrrr}
\toprule
 & \textbf{Leakage (\%)} $\downarrow$ & \textbf{RR} $\uparrow$ & \textbf{First} & \textbf{End to end} & \textbf{New key} \\
\textbf{Method} & \textbf{mean (min to max)} & & \textbf{token (s)} & \textbf{($\times$ plain)} & \textbf{(s)} \\
\midrule
\textit{Plain model} & 100.0 & 100.0 & 0.089 & 1.00 & none \\
Permutation & 50.2 (28.4 to 81.2) & 99.3 & 0.094 & 0.99 & 0.062 \\
\textbf{\ours{}} & \textbf{10.0 (8.2 to 11.5)} & 88.4 & 0.097 & 1.01 & 0.066 \\
\bottomrule
\end{tabular}
\end{table}

With a key per request, which compilation makes affordable, \ours{} leaks \res{leak-ours-req-min}\% to \res{leak-ours-req-max}\% and the per-request permutation \res{leak-perm-req-min}\% to \res{leak-perm-req-max}\%, \res{ratio-perm-ours-req-min} to \res{ratio-perm-ours-req-max} times as much on every corpus. On average over the six corpora, \ours{} with a key per request leaks \res{leak-ours-req-avg}\%, against \res{leak-perm-req-avg}\% for the per-request permutation and \res{leak-alienlm-3e4-avg}\% for AlienLM at $3{\times}10^4$ tokens per key. Served end to end by one system under the conditions of \Cref{thm:leakage}, with responses the compiled model generates and a fresh key per request, \ours{} leaks 8.2\% to 11.5\% (mean 10.0\%) against 28.4\% to 81.2\% (mean 50.2\%) for the permutation, at RR 88.4\% and within 1\% of the plain model's end-to-end latency (\Cref{tab:x19}). The leakage measured on reference responses thus carries over to the responses the model writes itself, and the client decrypts all 1{,}800 of them exactly. 

\ours{} reaches RR \res{rr-ours-q7}\%, above AlienLM (\res{rr-alienlm-q7}\%). The sanitizers reach at most \res{rr-custext-e10}\%. Only GSM8K tests generation, while the other six tasks score by type probability. On \res{x11-n} open-ended requests a pairwise judge prefers the plain model over \ours{} in \res{x11-loss}\% of them, and reference arms added afterwards lose \res{x11b-plain2-loss}\% for a second plain sample, \res{x11b-perm-loss}\% for the permutation, \res{x11b-k35-loss}\% for \ours{} at $K{=}35{,}000$ and \res{x11b-alien-loss}\% for AlienLM (\Cref{app:results}). At $K{=}35{,}000$ \ours{} matches the permutation, every compiled scheme beats AlienLM, and the loss at $K = \res{k-main}$ tracks coverage. Two further judges from other providers give the same order (\Cref{app:results}).

\subsection{Across Model Families and Sizes}\label{sec:grid}

\Cref{tab:grid} shows that \ours{} keeps \res{grid-ours-min}\% to \res{grid-ours-max}\% of every plain model's utility, with the loss on ARC-E, ARC-C, HellaSwag and, off the Qwen tokenizers, GSM8K (\Cref{tab:app-grid}). Off the Qwen tokenizers numbers merge up to three digits per token: on Llama~3.1 only \res{llama-num-covered} of \res{llama-num-total} number tokens are covered, and \res{gsm-sol-uncov-pct}\% of GSM8K reference solutions need one that is not, while the Qwen tokenizers write single digits, all covered. The loss shrinks with $K$, and on Llama~3.1 \ours{} leaks least at every lifetime (\Cref{app:results}).

\begin{table}[t]
\centering
\caption{\textbf{\ours{} keeps most of the plain model's utility across families and sizes.} RR against each plain model over seven tasks for the exact permutation and \ours{}, with $K$ scaled to each tokenizer's code budget.}
\label{tab:grid}
\providecolor{oursbg}{HTML}{E2EAF6}\providecolor{groupbg}{HTML}{EDEEF1}
\footnotesize
\setlength{\tabcolsep}{3pt}
\begin{tabular}{llrr}
\toprule
\textbf{Model} & \textbf{Size} & \textbf{Permutation} $\uparrow$ & \textbf{\ours{}} $\uparrow$ \\
\midrule
Qwen3-4B & 4B & 98.5 & 88.5 \\
Phi-4-mini & 3.8B & 98.7 & 84.3 \\
Qwen2.5-7B & 7B & 98.4 & 88.5 \\
OLMo-2-7B & 7B & 97.4 & 80.4 \\
Qwen3-8B & 8B & 98.4 & 89.4 \\
Llama-3.1-8B & 8B & 94.5 & 77.3 \\
Qwen2.5-14B & 14B & 99.4 & 88.4 \\
Phi-4 & 14B & 96.1 & 80.3 \\
\bottomrule
\end{tabular}
\end{table}

\subsection{Ablations}\label{sec:ablation}

Every privacy component lowers leakage and every utility component raises RR (\Cref{tab:ablation}). \Cref{tab:ablation} reports RR on Qwen2.5-7B and per-request leakage on development slices. Removing homophones, so that $B$ codes cover $B$ types, raises leakage from \res{abl-leak-full}\% to \res{abl-leak-perm}\% and RR to \res{abl-rr-perm}\%, since at a fixed covered set homophones cost no utility (\Cref{prop:compile}). Without spelling (\Cref{sec:allocation}) RR drops to \res{abl-rr-nosp}\% at similar leakage. One general table raises leakage, and domain tables keep RR between \res{rr-domtab-min}\% and \res{rr-domtab-max}\%. Dropping the output bias lowers RR, floor rounding raises leakage, and a $p(x)^\alpha$ allotment with $\alpha < 1$ lowers leakage at similar RR. We keep $\alpha = 1$, the allocation \Cref{prop:flat} analyzes. Larger $K$ raises RR and leakage, below the permutation's \res{abl-leak-perm}\% at every $K$ tested. Among the trade-off settings, a smaller $\alpha$ trims about half a point of leakage at almost no cost in RR, and $K = 35{,}000$ trades about two points of leakage for nine points of RR.

\begin{table}[t]
\centering
\caption{\textbf{Every component of \ours{} protects either privacy or utility.} RR and leakage per request on the six development slices of Qwen2.5-7B-Instruct (mean, the strongest of D, D+E1 and D+E2). The permutation covers $B$ types with one code each, and the trade-off settings trade privacy against utility.}
\label{tab:ablation}
\providecolor{oursbg}{HTML}{E2EAF6}\providecolor{groupbg}{HTML}{EDEEF1}
\footnotesize
\setlength{\tabcolsep}{5pt}
\begin{tabular}{lrr}
\toprule
\textbf{Variant} & \textbf{RR} $\uparrow$ & \textbf{Leakage (\%)} $\downarrow$ \\
\midrule
\textbf{Full \ours{} ($K = 15{,}000$)} & 88.5 & 3.13 \\
\midrule
\multicolumn{3}{@{}l}{\textit{Removing a privacy component}} \\[-1.5pt]
$-$ homophony (exact permutation) & 98.4 & 9.08 \\
$-$ domain table & 88.5 & 4.16 \\
$-$ largest remainder & 88.2 & 4.06 \\
\multicolumn{3}{@{}l}{\textit{Removing a utility component}} \\[-1.5pt]
$-$ spelling (escape pairs) & 65.3 & 3.47 \\
$-$ output bias & 85.7 & 3.13 \\
\multicolumn{3}{@{}l}{\textit{Trade-off settings}} \\[-1.5pt]
$\alpha = 0.5$ & 88.3 & 2.59 \\
$\alpha = 0.7$ & 87.9 & 2.59 \\
$K = 35{,}000$ & 97.5 & 5.25 \\
\bottomrule
\end{tabular}
\end{table}

\subsection{Why \ours{} Works}\label{sec:why}

\begin{figure}[t]
\centering
\includegraphics[width=\columnwidth,height=0.477\columnwidth,keepaspectratio]{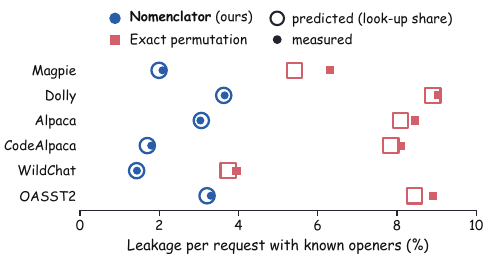}
\caption{\textbf{Under per-request keys, look-up of known plaintext predicts the leakage of decoder D.} Hollow markers: the look-up share predicted from the openers. Filled markers: what decoder D with known openers recovers. Circles for \ours{}, squares for the exact permutation, on the six test corpora. Beyond look-up, the adaptive attack also reads the code-equality pattern.}
\label{fig:theory}
\end{figure}

Under per-request keys the look-up prediction of \Cref{cor:perrequest} matches what decoder D with known openers recovers (\Cref{fig:theory}, D+E1, $\ell = 16$) on both schemes and every corpus, within \res{f5-gap-max} points, and from ciphertext alone D reads at most \res{leak-ours-cto-max}\% for \ours{} and \res{leak-perm-cto-max}\% for the permutation. D and D3 leak \res{ss-ours-req-min}\% to \res{ss-ours-req-max}\% for \ours{} and \res{ss-perm-req-min}\% to \res{ss-perm-req-max}\% for the permutation (\Cref{app:attacks}), and the LLM decoder and the adaptive attack, which read the code-equality pattern beyond look-up that \Cref{thm:leakage} says a per-request key reveals, raise both to the levels of \Cref{tab:main}. On the responses that one serving system generates, the order stays: per request, \ours{} leaks about a fifth of what the permutation leaks (\Cref{app:results}).

\subsection{Efficiency}\label{sec:efficiency}

A new key compiles in \res{key-compile-s}~s into a \res{adapter-kb}~KB adapter (\Cref{tab:efficiency}), against \res{reader-train-h-min} to \res{reader-train-h-max}~GPU-hours per key for a learned reader (a rank-64 LoRA, one epoch, \Cref{app:provenance}). A key installs in \res{install-index-ms}~ms as an index map, and 16 requests under 16 keys decode at \res{mixed-decode-pct}\% of plain-model speed. In the single serving system of \Cref{tab:x19}, which generates real responses under per-request keys, the first token arrives in 0.097~s and end-to-end time stays within 1\% of the plain model's, while compiling and installing each request's key add 0.066~s and 0.1~ms. Ciphertext carries \res{wire-min} to \res{wire-max} tokens per plaintext token (\Cref{tab:efficiency}).

\section{Conclusion}
\label{sec:conclusion}

A hosted model must read a user's request, yet the request need not be readable on its path, and each request can have its own cipher. A vocabulary permutation's protection comes not from its key but from the cipher family and the traffic each key carries, so no stronger key fixes it. \ours{}'s homophones flatten code statistics, and compilation makes a new key a recompile instead of a fine-tune, which is what makes a key per request affordable. Because the key changes with every request, an observer cannot pool traffic across requests, the pooling through which permutation keys leak most. Its leakage theorem states what such a key shows an observer, which codes repeat, and an adaptive attack trained on the observer's own encryptions measures how much of that it reads. Under the same attacks \ours{} leaks less than AlienLM at the same key lifetime and far less with a key per request, with most of the plaintext utility, and the advantage holds when one serving system generates real responses under every condition of the theorem at about the plain model's latency. Its scope, passive observers and an endpoint that holds the key, is detailed in \Cref{app:scope}.%

\label{body-end}

\section*{AI Use Statement}

LLM tools were used only to polish author-written text, related work, code, experimental analysis, and figures. They were not used for data creation or annotation, or for developing research ideas, claims, or conclusions. All outputs were reviewed and verified by the authors. The authors take full responsibility for all experimental results and for the entire content of this paper.

\section*{Impact Statement}

\ours{} keeps the content of LLM requests from the relays, gateways, logs and caches between a client and the inference endpoint, and lets each user, or each request, carry its own key at the cost of a recompile. It does not hide requests from the endpoint, which holds the key, so a provider can still apply its usage policies there. It is not a cryptographic guarantee of secrecy: an observer that knows part of the plaintext still reads some content, less when keys rotate per request, so \ours{} complements contractual and legal protections of user data rather than replacing them. Our attacks also show that permutation-based obfuscation leaks much of the content it carries, which matters to anyone who relies on it today, and we ran them only on released checkpoints and keys and on public corpora. All corpora are public, with WildChat and OASST2 filtered to English rows that pass their own safety labels (\Cref{app:algorithms}), and we collected no new data from people.

\section*{Acknowledgements}
Yan Lin was supported by a five-year PGTA scholarship from the School of Computing, Newcastle University. Yan Lin and Zhongliang Guo acknowledge computing resources provided through UKRI's AI Research Resource (AIRR) programme under allocation \mbox{0261-2403-5659-1}, for which Zhongliang Guo served as principal investigator.

\nocite{
  yam2025myface, guo2026artwork, guo2024laaca, liu2026diffprotect,
  guo2025pca, lin2026priorasskill, qian2026tdcount, wang2026harmreduction,
  zhao2026exploring, liu2026agentsurvey, liu2026phase, zhao2026metacognitive,
  yang2026pointcloud, zhou2026posecompass, li2026fedkd, zhao2026p2p,
  ai2026hardlabel, duan2026gaitprotector, lei2026gazesync, li2026safetwinnet,
  li2026w2sdefense, liu2026graybox, guo2025thesis, hu2025syntactic,
  li2025guardfed, guo2025beyond, li2025fairseg, zhao2025roptester,
  lei2025transferable, li2025flsurvey, qian2025perspective, qian2025t2icount,
  lei2025instant, zhao2025backdoorsurvey, guo2026affect, zhao2024weaktostrong,
  guo2024signature, qian2024semisupervised, guo2023siamese, guo2026protective,
  lin2026agentic, guo2026solo, zhao2024breaking, wang2025hripbench,
  guo2026serc, guo2026teacherreplay}
\bibliography{refs}
\bibliographystyle{icml2027}

\clearpage
\appendix
\renewcommand{\dbltopfraction}{0.9}\renewcommand{\topfraction}{0.9}\renewcommand{\textfraction}{0.05}
\renewcommand{\dblfloatpagefraction}{0.8}\renewcommand{\floatpagefraction}{0.8}
\section{Proofs}\label[appendix]{app:proofs}

\paragraph{Proof of \Cref{prop:key}.}
For a bijection key every occurrence of a type $v$ travels as the single code $\sigma_k(v)$, so $\mathrm{Enc}_{k_2}(x) = \tau(\mathrm{Enc}_{k_1}(x))$ with
$\tau = \sigma_{k_2} \circ \sigma_{k_1}^{-1}$, a permutation of the codes, and the codes at the known positions are related by the
same $\tau$. By \Cref{def:equivariant}, $A(\mathrm{Enc}_{k_2}(x), S) = A(\tau(\mathrm{Enc}_{k_1}(x)), S) = A(\mathrm{Enc}_{k_1}(x), S)$. The guesses agree for every
plaintext and every known set, so the expected leakage agrees as well. Consider an observer built from code counts, code co-occurrence counts and expectation maximization over an emission table. Such an observer is label-equivariant when its initialization and every candidate refresh are functions of code statistics and posteriors, and it breaks ties by position rather than by code label. By induction over the iterations, the posterior of every position and the emission table then commute with $\tau$, because the transition prior acts on plaintext types only.
Key construction, such as AlienLM's edit-distance and embedding-matched pairing, therefore cannot lower the leakage.
On every corpus, our attack gives the same leakage on all three keys to every reported digit (\Cref{sec:keyirrelevance}).
Under D, D+E1 and D+E2 the three keys give \res{leak-keys-D-magpie}\%, \res{leak-keys-E1-magpie}\% and \res{leak-keys-E2-magpie}\% on Magpie, \res{leak-keys-D-dolly}\%, \res{leak-keys-E1-dolly}\% and \res{leak-keys-E2-dolly}\% on Dolly, \res{leak-keys-D-alpaca}\%, \res{leak-keys-E1-alpaca}\% and \res{leak-keys-E2-alpaca}\% on Alpaca, \res{leak-keys-D-codealpaca}\%, \res{leak-keys-E1-codealpaca}\% and \res{leak-keys-E2-codealpaca}\% on CodeAlpaca, \res{leak-keys-D-wildchat}\%, \res{leak-keys-E1-wildchat}\% and \res{leak-keys-E2-wildchat}\% on WildChat, and \res{leak-keys-D-oasst2}\%, \res{leak-keys-E1-oasst2}\% and \res{leak-keys-E2-oasst2}\% on OASST2.
\hfill$\square$

\begin{corollary}[Involution keys]\label{cor:involution}
If every key of the family is an involution of the vocabulary, a known position whose type $x$ travels as the code $c$ also
reveals that the code $x$ stands for the type $c$, so known positions reveal up to twice as many pairs.
\end{corollary}

\begin{proof}
For an involution, $\sigma(\sigma(v)) = v$ for every type $v$. A known position of type $x$ with code $c = \sigma(x)$ therefore also
gives $\sigma(c) = x$: every occurrence of the type $c$ travels as the code $x$. Each known pair yields a second pair, unless
$c = x$ or the second pair is already known, so known positions reveal at most twice as many pairs.
\end{proof}

\paragraph{Proof of \Cref{prop:flat}.}
Largest-remainder rounding keeps every count within one of its quota, $|e(x) - (B - |\VK|)\,p(x)| < 1$, so
$h(x) = 1 + e(x) > (B - |\VK|)\,p(x)$. An occurrence of $x$ has probability $p(x)$ and picks each of its $h(x)$ codes with
probability $1/h(x)$, and the code sets of different types are disjoint, so $\pi(c) = p(x)/h(x) < 1/(B - |\VK|)$. A permutation key
has $h \equiv 1$, hence $\pi(\sigma(x)) = p(x)$. In traffic that follows $p'$ an occurrence of $x$ has probability $p'(x)$ while
$h(x)$ is unchanged, so $\pi(c) = p'(x)/h(x) < \frac{p'(x)}{p(x)} \cdot \frac{1}{B - |\VK|}$.
\hfill$\square$

\paragraph{Proof of \Cref{prop:compile}.}
(a) The compiled model reads $E'[y_i] = E[x(y_i)] = E[x_i]$ at every position, since $y_i \in H_k(x_i)$. Every later layer is unchanged
and receives the same inputs, so by induction over positions and layers every hidden state equals that of the plaintext model on
$x_{1:t}$. (b) By (a) the hidden state is the same $\boldsymbol{\phi}_t$. The logit of a code $c \in H_k(v)$ is
$W[v]\boldsymbol{\phi}_t - \log h(v) = \ell_v - \log h(v)$ with $\boldsymbol{\ell} = W\boldsymbol{\phi}_t$, every masked output has probability zero, and every
special or added token keeps its logit with $h = 1$. The $h(v)$ codes of $v$ therefore carry
$h(v) \exp(\ell_v - \log h(v)) = \exp(\ell_v)$ of unnormalized mass, and the normalizer is $\sum_{u \in \VK^{+}} \exp(\ell_u)$, so
$\sum_{c \in H_k(v)} P'(c \mid y_{1:t}) = \exp(\ell_v) / \sum_{u \in \VK^{+}} \exp(\ell_u) = P(v \mid x_{1:t}) / P(\VK^{+} \mid x_{1:t})$.

The implementation replaces $-\infty$ by a bias of $-M$, with $-10^4$ stored as $-9984$ in bfloat16, so $M \ge 9984$ (\Cref{app:algorithms}). The masked outputs then carry at most $\delta \le |\V|\, e^{\Lambda - M}$ times the covered mass, where $\Lambda$ is the spread of the logits. Part (b) therefore holds up to a factor between $1 - \delta$ and $1$, and $\delta$ is below single-precision resolution for any spread below several thousand. Part (a) holds exactly in floating point, since the compiled rows are copies. In bfloat16 the biased logit is rounded once more, and all codes of a type share this rounding under every key.
\hfill$\square$

\paragraph{Proof of \Cref{prop:lookup}.}
Fix an unknown occurrence of $x$ and let $c$ be its code. Each of the other $n_x - 1$ occurrences of $x$ is known with probability
$q$ and, its code being drawn uniformly and independently from $H_k(x)$, carries $c$ with probability $1/h(x)$, so it reveals $c$
with probability $q/h(x)$, independently across occurrences. Codes of other types never equal $c$, because code sets are disjoint.
The probability that no occurrence reveals $c$ is $(1 - q/h(x))^{n_x - 1}$, which gives $r_x$ for every unknown occurrence. Linearity of expectation then gives the statement about the expected counts. A permutation is the case $h = 1$.
\hfill$\square$


\section{Leakage-Parameterized Security}\label[appendix]{app:leakage}

We state what a per-request key hides, following the simulation approach of searchable encryption~\citep{curtmola2006sse}. A named leakage function describes the observer's view, and attacks on that leakage are measured separately, as in leakage-abuse attacks on searchable encryption~\citep{cash2015leakage,naveed2015inference}.

\paragraph{Setting.}
The public parameters are the code space $\C$ with $B = |\C|$, the covered types $\VK$, the counts $h$ with $\sum_{v \in \VK} h(v) = B$, the spelling $s$ and the chat frame.
The plaintext alphabet extends $\VK$ by the special and added tokens ($\VK^{+}$ of \Cref{prop:compile}). Each of these tokens is a type with a single code and is sent as itself, so its position and identity are part of the leakage.
A request text $t$, with any template text the client encrypts, becomes the spelled request $s(t)$ over this alphabet.
Its frame $\mathrm{fr}(t, r)$, which also depends on the plaintext $r$ of the response, travels in plaintext (\Cref{app:algorithms}). The frame carries the special and added tokens of the request and of its response, the message boundaries, every message's spelled length and the API metadata (model name, maximum new tokens, temperature, stop strings).
A key, written $\kappa$ here and $k$ in the main text, is an assignment $\kappa \colon \C \to \VK$ with $|\kappa^{-1}(v)| = h(v)$ for every $v$, so that $H_\kappa(v) = \kappa^{-1}(v)$.
We write $\mathcal{K}_h$ for the set of these assignments, $|\mathcal{K}_h| = B! / \prod_v h(v)!$.
Encryption replaces every covered type $v$ of the spelled messages, and of template text the client encrypts, by a code in $H_\kappa(v)$.
Every other position, a special or added token or template text outside the code space, is sent as itself and belongs to the frame.
Encryption, the patterns of \Cref{def:pattern} and the likelihoods below therefore concern the covered positions.
We write $x = (x_1, \dots, x_n) \in \VK^{n}$ for the covered types of a plaintext in order and $y = (y_1, \dots, y_n) \in \C^{n}$ for their codes. The frame positions, which the compiled model also reads, stay implicit.
The observer sees $y$ and the frame, and holds side information $z$: its prior, the public tables, the known positions $S$ with their types $x_S$, or any other knowledge of the request.
The counts $h$ are computed from public data, or their disclosure is accepted as one-time aggregate leakage outside the leakage function.

\begin{definition}[Leakage-parameterized security]\label{def:lsec}
A leakage function $\mathcal{L}$ maps the plaintext of a request, its text $t$ with the plaintext $r$ of its response, to a value $\mathcal{L}(t, r)$.
It may use its own coins and keep a state that holds the earlier plaintexts and its earlier values.
Consider a sequential game.
The adversary first fixes the side information~$z$.
At each step~$q$ it then chooses the request text $t^{(q)}$ from $z$, the earlier plaintexts, the earlier views and coins of its own.
In the real game the request is served under the key the cipher assigns to it, its response has plaintext $r^{(q)}$, and $\mathrm{view}^{(q)}$ is the wire view of the step: its frame, its request codes and its response codes.
In the simulated game $r^{(q)}$ is drawn from a response law $\rho$ given $t^{(q)}$ and the earlier plaintexts, which involves no key, and $\mathrm{view}^{(q)} = \mathrm{Sim}(\mathcal{L}(t^{(q)}, r^{(q)}))$, where the simulator $\mathrm{Sim}$ may keep a state built from its own coins and the earlier leakage values.
The served cipher is \emph{perfectly $\mathcal{L}$-secure} with response law $\rho$ if some $\mathrm{Sim}$ makes the two games give
\[
  \bigl(z,\, (t^{(q)}, r^{(q)})_{q},\, (\mathrm{view}^{(q)})_{q}\bigr)
\]
the same joint law, for every adversary and every number of steps.
\end{definition}

Because the two games agree jointly with the plaintexts and the side information, every observer $A$ that reads $z$ and the views hits every target $g$ of the plaintexts and $z$ with the same probability in both games. The type at an unknown position is one such target.
In the simulated game the views are built from the leakage values with the simulator's coins alone, so whatever an observer infers, it could infer from the leakage and $z$.

\begin{definition}[Patterns]\label{def:pattern}
The equality pattern $\Pi(u)$ of a sequence $u = (u_1, \dots, u_n)$ is the partition of $\{1, \dots, n\}$ in which $i$ and $j$ share a block if and only if $u_i = u_j$.
It includes the length $n$.
A partition $\pi$ refines $\Pi(x)$, written $\pi \preceq \Pi(x)$, if every block of $\pi$ lies inside one block of $\Pi(x)$.
For a type $v$, $n_v(x)$ counts its occurrences in $x$ and $j_v(\pi)$ the blocks of $\pi$ among them.
We write $(a)_j = a(a-1)\cdots(a-j+1)$ for the falling factorial, with $(a)_0 = 1$.
The deterministic leakage is $\mathcal{L}_{\mathrm{det}}(x) = \Pi(x)$, the type-equality pattern.
The homophonic leakage is
\begin{equation}\label{eq:patternlaw}
\begin{split}
  \mathcal{L}_{h}(x) &= \Pi\bigl((x_1, U_1), \dots, (x_n, U_n)\bigr), \\
  & \quad U_i \sim \mathrm{Unif}\{1, \dots, h(x_i)\} \text{ independently,} \\[2pt]
  \lambda_h(\pi; x)
  &= \Pr[\mathcal{L}_h(x) = \pi] \\
  &= \mathbf{1}[\pi \preceq \Pi(x)]
  \prod_{v \in \VK} \frac{(h(v))_{j_v(\pi)}}{h(v)^{n_v(x)}},
\end{split}
\end{equation}
a random refinement of $\Pi(x)$.
The labels of different types are independent. For one type, $n_v$ independent uniform labels from $h(v)$ values fall into a given partition of $j$ blocks in $(h(v))_j$ of the $h(v)^{n_v}$ labelings.
For $h \equiv 1$, $\lambda_h(\pi; x) = \mathbf{1}[\pi = \Pi(x)]$.
\end{definition}

\begin{assumption}[Uniform per-request keys]\label{ass:key}
\textup{(K)} Every request's key $\kappa_q$ is uniform over $\mathcal{K}_h$.
\textup{(D)} Every occurrence the client encrypts draws its code uniformly from $H_{\kappa_q}(x_i)$, independently of the other occurrences.
\textup{(I)} Every request draws a fresh key and fresh draws, independent of everything else: the side information, the adversary's coins and the keys, draws and endpoint coins of the other requests.
\end{assumption}

\begin{assumption}[Response conditions]\label{ass:resp}
\textup{(R1)} No template text the compiled model reads carries a code in plaintext: the client encrypts it under the request key, or it stays out of the code space.
\textup{(R2)} The endpoint samples exactly from the compiled distribution, without greedy decoding or top-$p$, top-$k$ or min-$p$ truncation, and no stop string, logit bias or other rule of the endpoint reads a code's id or text.
\textup{(R3)} No repetition, presence or frequency penalty is applied.
\textup{(R4)} No log-probabilities or top-logprobs are returned.
\textup{(R5)} The endpoint's sampling coins are fresh and secret.
\textup{(R6)} All codes of a type receive bit-identical logits on the serving stack.
\end{assumption}

Conditions~(R2) and~(R6) concern the sampler, the matrix multiply and vocabulary sharding under tensor parallelism, properties that a deployment asserts.
Under~(R1) the encrypted template text is public, so it enters $z$ as known plaintext of its request.

\begin{remark}[Why each condition is needed]\label{rem:conditions}
Each failure below makes the response depend on the codes beyond their types, shows the observer more than the codes, or changes the response law of \Cref{lem:response}.
A code in plaintext template text is read by the compiled model as the type the key assigns to it, so the response plaintext depends on that assignment~(R1).
Greedy decoding breaks the tie among the equal logits of a type by token id, so it returns the lowest id among the codes the key gave that type~(R2).
Truncation by top-$p$, top-$k$ or min-$p$ ranks single codes, whose probabilities divide that of their type by $h$, so it changes the type law, which involves no key, and a top-$p$ or top-$k$ cutoff that falls inside the codes of one type keeps some of them by token id~(R2).
A stop string that matches the text of a code ends the response when that code is drawn, so whether the response goes on depends on the type the key gave that code, and a logit bias on a code id moves probability to whichever type holds that code~(R2).
A repetition, presence or frequency penalty lowers the logits of the codes already in the context, so the next type depends on which codes the earlier occurrences drew and not only on their types~(R3).
Returned top log-probabilities show which codes tie with the drawn one and so reveal the homophone groups, and the log-probability of the drawn code alone is that of its type minus $\log h(v)$, a function of the plaintext that the leakage does not contain~(R4).
An observer that knows the sampling coins can rerun the sampler, whose choice among the codes of a type follows their order in the vocabulary, so the drawn code tells it where the key placed that type's codes~(R5).
Logits that differ within a type through rounding on the serving stack give its codes unequal probabilities that follow their places in the vocabulary or its shards, which the key chose~(R6).
Under \Cref{ass:resp} none of this happens: by \Cref{lem:response} the response plaintext does not depend on the key, and each response code is uniform among the codes of its type.
\end{remark}

\begin{lemma}[Exact likelihood]\label{lem:likelihood}
Under \textup{(K)} and \textup{(D)}, for every plaintext $x \in \VK^{n}$ and every $y \in \C^{n}$ whose pattern $\Pi(y)$ has $m$ blocks,
\[
  \Pr[\mathrm{Enc}_\kappa(x) = y]
  \;=\; \frac{\lambda_h(\Pi(y);\, x)}{(B)_m}.
\]
\end{lemma}

\begin{proof}
Given the key, the occurrences draw independently, so
$\Pr[y \mid \kappa, x] = \prod_{i} \mathbf{1}[\kappa(y_i) = x_i] / h(x_i)$,
and averaging over the uniform key gives
$\Pr[y \mid x] = \prod_v h(v)^{-n_v(x)} \cdot N(y, x) / |\mathcal{K}_h|$,
where $N(y, x)$ counts the keys with $\kappa(y_i) = x_i$ for every $i$.
Let the blocks of $\Pi(y)$ carry the distinct codes $c_1, \dots, c_m$.
If some block holds two different types, $N = 0$ and $\Pi(y) \not\preceq \Pi(x)$.
Otherwise each $c_j$ is forced onto the type of its block, the type $v$ receives $j_v = j_v(\Pi(y))$ forced codes, and the other $B - m$ codes fill the remaining $h(v) - j_v$ places of every type, so
$N = (B - m)! / \prod_v (h(v) - j_v)!$,
which is zero when some $j_v > h(v)$.
With $|\mathcal{K}_h| = B! / \prod_v h(v)!$,
\begin{multline*}
  \Pr[y \mid x]
  = \frac{(B-m)!}{B!}
  \prod_v \frac{h(v)!}{(h(v) - j_v)!\; h(v)^{n_v(x)}} \\
  = \frac{1}{(B)_m}
  \prod_v \frac{(h(v))_{j_v}}{h(v)^{n_v(x)}},
\end{multline*}
which is $\lambda_h(\Pi(y);\, x) / (B)_m$ by \eqref{eq:patternlaw}.
\end{proof}

The type law is the next-token law of part~(b) of \Cref{prop:compile}, the plaintext model's distribution renormalized over $\VK^{+}$, at the serving temperature (\Cref{app:algorithms}).
For a spelled request $x$ and a response plaintext $r$, let $P(r \mid x)$ be the probability that the type law generates $r$ after $x$, token by token up to an end token or the maximum length in the frame.
It involves no key.

\begin{lemma}[Response law]\label{lem:response}
Under \Cref{ass:key,ass:resp}, let a request with spelled form $x$ be served under its key.
For every response plaintext $r$ and every sequence $y$ of codes for $x \,\|\, r$ whose pattern $\Pi(y)$ has $m$ blocks, the response is $r$ and the codes of $x \,\|\, r$ are $y$ with probability
\[
  P(r \mid x)\, \frac{\lambda_h(\Pi(y);\, x \,\|\, r)}{(B)_m}.
\]
Under every key, the response plaintext has the law $P(\cdot \mid x)$.
\end{lemma}

\begin{proof}
Fix the key $\kappa$ and write $w = x \,\|\, r$.
By~(R1) every code the compiled model reads stands for the type that $\kappa$ gives it, and the frame positions are read as themselves.
By part~(a) of \Cref{prop:compile}, whose proof applies unchanged to positions sent as themselves, the hidden state after every prefix of the transcript therefore equals that of the plaintext model on the types of the prefix.
By the compiled bias and~(R6), all codes of a type $v$ then share one probability, the type law's probability of $v$ divided by $h(v)$ (part~(b) of \Cref{prop:compile}).
By~(R2), (R3) and~(R5) the endpoint draws the next code from this law with fresh coins, and no rule of the endpoint reads a code's id or text.
The response therefore stops at an end token or at the maximum length, both read from the types.
Drawing a code this way draws its type from the type law given the types so far and then a code uniformly from the codes of that type.
With~(D) for the request codes,
\[
  \Pr[y, r \mid \kappa, x]
  = P(r \mid x) \prod_{i} \frac{\mathbf{1}[\kappa(y_i) = w_i]}{h(w_i)},
\]
where the product, over the positions of $w$, is the probability that encrypting $w$ under $\kappa$ gives $y$.
Summing over $y$ gives $\Pr[r \mid \kappa, x] = P(r \mid x)$ for every key.
Averaging over the uniform key by~(K) and applying \Cref{lem:likelihood} to $w$ gives the claim.
\end{proof}

\begingroup
\renewcommand{\thetheorem}{\ref{thm:leakage}}
\begin{theorem}[Per-request leakage, full statement]\label{thm:leakage-full}
Let $\mathrm{Sim}$ pass on the frame it receives and label the blocks of the pattern it receives with distinct codes drawn uniformly from $\C$, and let the response law be $P$ of \Cref{lem:response}.
\begin{enumerate}[label=(\alph*)]
\item Under \Cref{ass:key,ass:resp}, \ours{} with a fresh key per request is perfectly $\mathcal{L}$-secure (\Cref{def:lsec}) with
$\mathcal{L}(t, r) = \bigl(\mathrm{fr}(t, r),\, \mathcal{L}_h(s(t) \,\|\, r)\bigr)$: the frame and the code-equality pattern of the request with its response, whose law given the plaintext is the refinement law $\lambda_h(\cdot\,;\, s(t) \,\|\, r)$ of \eqref{eq:patternlaw}.
This holds for any number of adaptively chosen requests, any prior and side information, and observers with unbounded computation.
\item Under \Cref{ass:key,ass:resp}, the code-space permutation with a fresh uniform key per request ($h \equiv 1$) is perfectly $\mathcal{L}$-secure with $\mathcal{L}(t, r) = \bigl(\mathrm{fr}(t, r),\, \Pi(s(t) \,\|\, r)\bigr)$, the type-equality pattern, which is the leakage of deterministic encryption~\citep{bellare2007deterministic} applied token by token.
\item Let one key, uniform over $\mathcal{K}_h$ and independent of $z$ and of the adversary's coins, serve a sequence of requests whose choice does not depend on the codes the observer saw: fixed in advance, or written by the client from plaintext as in a conversation.
Formally, every request text is chosen from $z$, the earlier plaintexts and the adversary's coins.
Let every new occurrence draw a fresh code by~(D), every response use fresh endpoint coins and the other conditions of \Cref{ass:resp} hold.
Then the conclusions of (a) and (b) hold against every adversary that chooses its requests this way, with the concatenation $u$ of the new messages and responses under the key in place of $s(t) \,\|\, r$ and with the response law reading the whole sequence so far.
At step~$q$, $\mathcal{L}$ gives the frame of the step and the pattern of $u$ up to that step, which links occurrences across requests, and $\mathrm{Sim}$ keeps the codes it gave earlier blocks.
History resent as cached ciphertext copies codes already sent and enters $u$ once.
\end{enumerate}
\end{theorem}
\addtocounter{theorem}{-1}
\endgroup

\begin{proof}
(a) Fix an adversary.
We show by induction over $q$ that the two games give the plaintexts, the views and $z$ up to step~$q$ the same joint law.
Both games start from the same $z$.
Assume the claim up to step $q - 1$ and condition on this history and on $t^{(q)}$, which the adversary draws from it by the same rule in both games, and write $x = s(t^{(q)})$.
In the real game the key, the draws and the endpoint coins of step~$q$ are independent of this history and of $t^{(q)}$ by~(I) and~(R5), and the endpoint reads this request alone.
By \Cref{lem:response} the response plaintext $r$ and the codes $y$ of $x \,\|\, r$ therefore have the joint law $P(r \mid x)\, \lambda_h(\Pi(y);\, x \,\|\, r) / (B)_m$.
By~(R4) the view of the step is the frame $\mathrm{fr}(t^{(q)}, r)$ with $y$.
In the simulated game $r$ is drawn from $P(\cdot \mid x)$, and $\mathcal{L}$ draws a pattern $\pi$ with law $\lambda_h(\cdot\,;\, x \,\|\, r)$ using fresh coins.
Whenever $\lambda_h(\pi;\, x \,\|\, r) > 0$, every type $v$ has $j_v(\pi) \le h(v)$ blocks, so $\pi$ has $m = \sum_v j_v(\pi) \le B$ blocks, and $\mathrm{Sim}$ gives each labeling of $\pi$ with distinct codes the probability $1 / (B)_m$.
A sequence $y$ arises only from its own pattern $\Pi(y)$, so given $r$ the simulated codes equal $y$ with probability $\lambda_h(\Pi(y);\, x \,\|\, r) / (B)_m$, and the frame is passed on.
The conditional laws of step~$q$ agree, which completes the induction.

(b) With $h \equiv 1$, $(1)_j = 0$ for $j \ge 2$, so $\lambda_h(\pi;\, w) = \mathbf{1}[\pi = \Pi(w)]$ and $\mathcal{L}_h(w) = \Pi(w)$ for every plaintext $w$, and (a) applies with the covered types and the spelling of the permutation.

(c) Fix $z$ and all plaintexts, and let $y$ be the codes of $u$.
Given the key, the probability of the run is a product of two factors.
The first collects the adversary's choices, which read $z$, the earlier plaintexts and its coins, and the response laws, which read the types of the history by the argument of \Cref{lem:response}, so it involves neither the key nor the codes.
The second is $\prod_i \mathbf{1}[\kappa(y_i) = u_i] / h(u_i)$, by~(D) for the new messages and by the argument of \Cref{lem:response} for the responses.
The key is independent of $z$ and of the adversary's coins, so averaging over it and applying \Cref{lem:likelihood} to $u$ shows that the plaintexts have the law of the first factor and that, given them and $z$, the codes have the law $\lambda_h(\Pi(y);\, u) / (B)_m$.
In the simulated game the choices also read no view, so the plaintexts have the same law.
There $\mathcal{L}$ keeps the labels $U_i$ of earlier positions in its state and draws them for the new positions, so its values are the prefixes of one draw of $\mathcal{L}_h(u)$.
$\mathrm{Sim}$ keeps the codes of earlier blocks and gives every new block a distinct unused code drawn uniformly, and these sequential draws without replacement label the blocks of $\mathcal{L}_h(u)$ with distinct uniform codes.
By the count of part~(a) the simulated codes then have the law $\lambda_h(\Pi(y);\, u) / (B)_m$.
The frames and the resent history are functions of the plaintexts and of earlier codes, which $\mathrm{Sim}$ copies.
With $h \equiv 1$ the same argument gives (b) for the concatenation.
\end{proof}

\begin{remark}[Coverage-matched permutation]\label{rem:coverage}
The coverage-matched permutation covers the types of \ours{} with the same spelling and one code each.
Its per-request keys are fresh uniform bijections from $\VK$ onto a secret subset $C_0 \subseteq \C$ of $|\VK|$ codes, which is drawn once, independently of every plaintext and of~$z$.
It is perfectly $\mathcal{L}$-secure with the leakage of part~(b), through a simulator whose state is $C_0$: it draws $C_0$ once from its law and labels the pattern of each request with its response by distinct codes of $C_0$ drawn uniformly.
\emph{Proof sketch.}
Given $C_0$, the bijections that send $m$ specified types to $m$ specified codes of $C_0$ number $(|\VK| - m)!$ of $|\VK|!$, so every labeling of a pattern with $m$ blocks has probability $1/(|\VK|)_m$, and part~(b) applies with $C_0$ as the code space.
Both games draw $C_0$ from the same law, independently of everything else, so they agree jointly.
\end{remark}

\begin{remark}[Keys and draws from a pseudorandom function]\label{rem:prf}
A deployment derives the key of a conversation from a pseudorandom function $F_{\mathsf{sk}}$ at the conversation index. The draw of every occurrence comes from $F_{\mathsf{sk}}$ at its (conversation, turn, position) index, with domain-separated inputs that never repeat.
A sampler turns these outputs into keys and draws within a small statistical distance of uniform ones, and the endpoint's sampling coins stay fresh and secret.
Every probabilistic polynomial-time adversary then tells the real game apart from the simulated game with advantage at most that of a related adversary against $F$ plus the sampler's statistical distance summed over the keys and draws used.
The simulated game is that of part~(a) when every conversation holds one request, and that of part~(c) for the turns of one conversation whose requests meet its condition.
\emph{Proof sketch.}
A standard hybrid replaces $F_{\mathsf{sk}}$ by a random function.
The related adversary plays the client and the endpoint itself, takes the keys and draws from its oracle at the same indices and outputs the guess of the adversary, so this step costs the advantage against $F$.
With a random function and inputs that never repeat, the keys and draws are independent and uniform up to the sampler's distance.
This is \Cref{ass:key} across single-request conversations and the setting of part~(c) within one conversation, where the theorem gives the simulated game.
A repeated conversation index with fresh draws reuses the key, which part~(c) covers when the later requests do not depend on the codes the observer saw, and \Cref{rem:injection} excludes otherwise.
A repeated index with reused draws gives a type the same code at the same draw in both requests, so it is outside the theorem.
\end{remark}

\begin{remark}[Injection under a lifetime key]\label{rem:injection}
Part~(c) excludes a later request of the same key chosen from the codes the observer saw, as when an observer injects text, a pasted page or a retrieved document, after reading the traffic of a lifetime key.
Its proof fixes all plaintexts first, which needs a law of the plaintexts that involves no code.
Under per-request keys the same injection is covered by part~(a), whose requests may depend on every earlier view, because each step draws a fresh key.
\end{remark}

In the corollaries below, $w = s(t) \,\|\, r$ is the plaintext of a request with its response, $y$ stands for its codes and $m$ for the number of blocks of $\Pi(y)$, all under \Cref{ass:key,ass:resp}.
For a request alone, $w = s(t)$ and \Cref{ass:key} suffices.
By \Cref{lem:response} and~(I), given $w$ and $z$ the codes follow the law $\lambda_h(\Pi(y);\, w) / (B)_m$ of \Cref{lem:likelihood}.

\begin{corollary}[The Bayes observer reads the codes only through their pattern]\label{cor:bayes}
Under \Cref{ass:key,ass:resp}, for every prior and side information $z$,
\[
  \Pr[w \mid z, y]
  \;=\; \frac{\Pr[w \mid z]\, \lambda_h(\Pi(y);\, w)}
  {\sum_{w'} \Pr[w' \mid z]\, \lambda_h(\Pi(y);\, w')}
\]
over the plaintexts $w$ whose frame is the one on the wire.
The posterior depends on $y$ only through $\Pi(y)$ and the frame, so for every loss there exists a Bayes-optimal observer that is a function of $z$, the frame and $\Pi(y)$, and is label-equivariant (\Cref{def:equivariant}).
On average over a uniform key, no observer beats the best label-equivariant one. \Cref{prop:key} says separately that each label-equivariant observer does equally well on every key of a bijection family, including structured keys such as AlienLM's~\citep{alienlm2026}.
Averaged over a uniform key, observers that read code labels, such as the mirror variants of \Cref{cor:involution}, gain nothing.
\end{corollary}

\begin{proof}
Bayes' rule with the law of the codes given $w$ and $z$, restricted to the plaintexts whose frame is the observed one.
The factor $1/(B)_m$ depends on $y$ only and cancels.
\end{proof}

\begin{corollary}[A random refinement]\label{cor:refine}
Under \Cref{ass:key,ass:resp}, given $w$, the pattern of \ours{} splits the $n_v$ occurrences of each type $v$ into $j_v \le h(v)$ blocks by independent uniform labels, independently across types, with $\mathbb{E}[j_v] = h(v)\bigl(1 - (1 - 1/h(v))^{n_v}\bigr)$ and $\Pr[j_v = n_v] = (h(v))_{n_v} / h(v)^{n_v} \ge 1 - n_v(n_v - 1) / (2h(v))$.
A type with $h(v) = 1$ is not refined.
The look-up of \Cref{prop:lookup} and \Cref{cor:perrequest} is the event that an unknown occurrence shares its block with a known one.
\end{corollary}

\begin{proof}
Given any key and $w$, the codes of the $n_v$ occurrences of each type $v$ are independent uniform draws from the $h(v)$ codes of $H_\kappa(v)$, independently across types, by~(D) for the request and by the proof of \Cref{lem:response} for the response.
The pattern is therefore $\mathcal{L}_h(w)$ of \eqref{eq:patternlaw} with these codes as labels, and $j_v$ counts the distinct codes.
The expectation $h(v)(1-(1-1/h(v))^{n_v})$ is the mean number of occupied bins in the occupancy problem, and the lower bound on $\Pr[j_v = n_v]$ is $1$ minus the birthday union bound on a collision.
\end{proof}

\begin{corollary}[Bound by the true homophone groups]\label{cor:oracle}
$\mathcal{L}_h(w)$ is a randomized function of $\Pi(w)$ and the counts $(h(w_1), \dots, h(w_n))$.
Under \Cref{ass:key,ass:resp}, for every prior and loss, the Bayes-optimal observer of \ours{} therefore does no better than a Bayes-optimal observer told the frame, the type-equality pattern and the count of every position, which is the view of the oracle merge (\Cref{app:attacks}) and that of the coverage-matched permutation told the counts.
\end{corollary}

\begin{proof}
Given $\Pi(w)$ and the counts, draw the labels $U_i$ class by class as in \Cref{def:pattern}, which reproduces the law of $\mathcal{L}_h(w)$, then apply $\mathrm{Sim}$ and pass the frame on.
By part~(a) of \Cref{thm:leakage} the result has the law of the real view given $w$ and $z$, and its coins are independent of both.
A view that is a garbling of another cannot lower the Bayes risk.
\end{proof}

A Bayes-optimal observer told the true homophone groups thus bounds every observer of \ours{}.
Because the oracle merge of \Cref{app:attacks} runs the HMM decoder on the true groups, it is one estimate of this bound from below, never a ceiling, and a stronger decoder can exceed it.
The bound comes from the coverage-matched permutation told the counts, not from a permutation alone, so the comparison between \ours{} and the permutation stays empirical.

\begin{corollary}[Per-request keys]\label{cor:perrequest}
Under \Cref{ass:key}, let every request carry its own key and let the observer know the first $\ell$ tokens of every request. An unknown occurrence of a
type $v$ is decoded by look-up with probability $1 - (1 - 1/h(v))^{\ell_v}$, where $\ell_v$ is the number of occurrences of $v$ among the
$\ell$ known tokens of the same request. A permutation key decodes every later occurrence of every known type, whereas a homophonic key
decodes each with probability at most $\ell_v / h(v)$.
\end{corollary}

\begin{proof}
By~(I) of \Cref{ass:key}, the key and draws of one request are independent of every other, so codes revealed in another request say nothing about the codes of this one, and only the $\ell$ known tokens of the same request matter.
They contain $\ell_v$ occurrences of $v$, whose codes are $\ell_v$ independent uniform draws from $H_\kappa(v)$.
An unknown later occurrence of $v$ draws its code independently and uniformly from $H_\kappa(v)$ and is decoded by look-up exactly when its code equals one of the revealed codes, which fails with probability $(1 - 1/h(v))^{\ell_v}$.
For a permutation $h = 1$, so every later occurrence of every known type is decoded.
For $h(v) \ge 1$ the union bound gives at most $\ell_v / h(v)$.
\end{proof}

In our attack corpora a request includes its reference response, which the client encrypts by~(D).
Under \Cref{ass:resp} a response from the endpoint also draws each code uniformly from $H_\kappa(v)$ given the key (proof of \Cref{lem:response}), so \Cref{cor:perrequest} covers its unknown occurrences as well.

\paragraph{Our experiments and the conditions.}
The attack corpora join each request with its reference response under one key, and the client encrypts both (\Cref{app:algorithms}), so the measured leakage is that of a response meeting \Cref{ass:resp}.
The utility tables keep the plaintext chat template, which does not meet~(R1), and a deployment encrypts the template text at the RR change measured in \Cref{app:algorithms}.
On Qwen2.5 they also keep the shipped repetition penalty, which does not meet~(R3). Dropping it on GSM8K keeps the seven-task RR within the range of \Cref{app:protocol}.
The greedy runs of \Cref{app:protocol} do not meet~(R2), but neither departure affects the attack corpora, whose responses the client encrypts.
Our keys are integer seeds of the NumPy generator, a simulation of ideal keys. A deployment derives keys and draws with a cryptographic key-derivation function as in \Cref{rem:prf} (\Cref{app:algorithms}).
The escape pairs of the utility ablation without spelling stay fixed across per-request keys, so the theorem does not cover that ablation.

\paragraph{What the theorem does not give.}
\Cref{thm:leakage} names the leakage, it does not make it small.
(i)~It is not semantic security.
Two requests of different spelled length are told apart with certainty, and so are two requests in which some pair of positions holds one type with a single code in one request and two different types in the other.
In general the pattern can determine much of the request, as decipherment of substitution ciphers shows~\citep{kambhatla2018neural}, and language models trained with a fresh random embedding per sequence still learn from such patterns~\citep{huang2023lexinvariant}.
The attacks of \Cref{app:attacks} measure how much an observer recovers from the pattern and its prior, and by the theorem the ciphertext gives these attacks nothing beyond the pattern and the frame.
(ii)~The refinement depends on $h$, which follows public frequencies, so the pattern reveals frequency classes: the covered types with a single code are encrypted deterministically even within a request, and a block structure with many distinct codes points to a frequent type.
(iii)~Under one key over several requests (part~(c)) the pattern spans every request under the key, and cross-request repetitions accumulate (\Cref{prop:lookup}).
(iv)~The response is covered only when it meets \Cref{ass:resp} (\Cref{rem:conditions}).
Plaintext template codes in the code space make the response plaintext depend on the key, and a penalty, even on encrypted codes, changes the law of the pattern.
(v)~The frame and the spelled lengths are leaked by definition. Timing lies outside the modeled view, and an active observer that alters codes and watches the reply, or that reads key material at the endpoint or in the deployment channel, is outside the threat model.
Text an observer injects, a pasted page or a retrieved document, places known plaintext where the observer chooses.
Under per-request keys part~(a) covers this injection, while injection under a lifetime key is outside part~(c) (\Cref{rem:injection}). Our suite places known plaintext at openers and random positions.
(vi)~\Cref{rem:prf} holds only against efficient observers, and the NumPy generator of our experiments is not a pseudorandom function.

\paragraph{Brute-force check.}
An enumeration over all 60 keys of a toy cipher with $B = 6$ and $h = (3, 2, 1)$ confirms \Cref{lem:likelihood} on six requests.
On three requests of the same toy, a one-token reply reads only the request's types and returns a uniform code of its type.
The joint law of the request codes and the reply code is then a function of their pattern, as \Cref{lem:response} implies. A reply that reads a code label as a type breaks this property.
The script is part of our code release.

\paragraph{Relation to earlier notions.}
The permutation applies deterministic encryption~\citep{bellare2007deterministic} token by token, so its leakage is the equality pattern. The invariance of that pattern under a uniformly random substitution is folklore (isomorphs).
Frequency-smoothing encryption~\citep{lacharite2018fse} also draws one of several ciphertexts per value.
What \Cref{thm:leakage} and \Cref{cor:oracle} add is the exact refinement law under per-request rekeying over a fixed code space and the comparison with the observer told the true groups.

\section{Allocation, Spelling and Rekeying}\label[appendix]{app:algorithms}

\noindent\textbf{Code space.} A token of the provider's vocabulary $\V$ qualifies as a code when it is not a special or added token and its decoded string has at least two characters, a space followed only by ASCII letters. Encoding this string again must also give back the same single token id. The four qualifying tokens with the smallest ids serve as public escape tokens, used only in the ablation without spelling as the first token of an escape pair. The code space $\C$ holds the remaining qualifying tokens, and the code budget $B = |\C|$ counts them. Every code begins with a space, so the tokenizer splits ciphertext at code boundaries. \Cref{tab:app-budget} gives $B$ and $K$ for every tokenizer, where $K$ scales with $B$ by the registered rule (\Cref{app:provenance}). Qwen2.5 and Qwen3 share the same byte-pair encoding and therefore the same code space.

\begin{table}[t]
\centering
\caption{\textbf{Code budget and frequency cutoff per tokenizer.} $B$ counts the space-prefixed letter tokens that re-tokenize to themselves, minus four public escape tokens. The covered types are the $K$ most frequent types plus every single-byte token, and $K = \mathrm{round}(15{,}000\,B/41{,}543)$.}
\label{tab:app-budget}
\small
\begin{tabular}{lrrr}
\toprule
\textbf{Tokenizer} & \textbf{Vocabulary} & \textbf{$B$} & \textbf{$K$} \\
\midrule
Qwen2.5 & 151{,}665 & 41{,}543 & 15{,}000 \\
Qwen3 & 151{,}669 & 41{,}543 & 15{,}000 \\
Llama 3.1 & 128{,}256 & 43{,}040 & 15{,}541 \\
Phi-4 & 100{,}352 & 41{,}362 & 14{,}935 \\
OLMo-2 & 100{,}278 & 41{,}362 & 14{,}935 \\
Phi-4-mini & 200{,}029 & 68{,}055 & 24{,}573 \\
\bottomrule
\end{tabular}
\end{table}

\noindent\textbf{Allocation.} \Cref{alg:allocation} lists the allocation, the spelling and the per-request key. The covered types $\VK$ are the $K$ most frequent types of the public table $T$ together with every single-byte token, which gives 15{,}160 covered types on the Qwen tokenizer at $K = 15{,}000$. Each covered type receives one code. The other $B - |\VK|$ codes become extra homophones, allotted in proportion to $w(x)^{\alpha}$ with $\alpha = 1$.
Here $w(x)$ is the frequency of $x$ in spelled text: its own count in $T$ plus one, plus, for every uncovered type, its count in $T$ times the number of times $x$ occurs in its spelling. With $\alpha = 1$, the shares are those of \Cref{prop:flat}, whose $p$ is the normalized $w$ over the covered types, that is, the smoothed distribution of the covered types in spelled text, which is what the codes see in traffic. Largest-remainder rounding turns these shares into whole numbers. Every covered type first takes the integer part of its share, and the codes left over go to the largest fractional parts. Equal fractional parts go to the type that comes first in the covered order, the public frequency order with the added single-byte tokens last. The counts $h(x)$ sum to $B$. In the deployed Qwen cipher, 7{,}995 covered types keep a single code, and the most frequent type receives 829.

\noindent\textbf{Spelling.} For an uncovered type $x$, a dynamic program over the bytes of $x$ finds its spelling $s(x)$, the fewest covered pieces whose byte strings concatenate to $x$. Ties go to the pieces of higher public frequency, that is, to the smaller sum of $\log(1 + \mathrm{rank})$ over the public frequency ranks of the pieces. Since every single-byte token is covered, every type has a spelling, and decoding its pieces returns the same bytes. At $K = 15{,}000$, spelled tokens make up \res{spelled-share}\% of held-out general text.

\noindent\textbf{Keys and rekeying.} In our experiments, keys come from a seeded pseudorandom generator, with one derived key per request. A deployment instead derives the key of a conversation from a secret seed with a cryptographic key-derivation function, and the code draws of every turn and position from the conversation, the turn and the position, or from a counter-mode stream that never rewinds, so no draw repeats, and the endpoint's sampling coins are fresh and secret (\Cref{app:leakage}). The compiled tables are installed through the deployment channel (\Cref{sec:problem}), so no key material travels with a request. Managed weight-import services~\citep{bedrockcmi2026} import a model in minutes and fit long-lived keys, not per-request ones. The seed draws a uniform random permutation of the $B$ codes and cuts it into consecutive blocks of sizes $h(x)$, taken in the order of the covered types, and the block of $x$ becomes $H_k(x)$. Encryption replaces every occurrence of a covered type $x$ by one of its $h(x)$ codes, drawn uniformly, and treats every piece of a spelled type as an occurrence of its own. A per-request key keeps the public allocation, which consists of the covered types, the counts $h$ and the spelling, and redraws only the assignment. A fresh permutation of the codes, seeded by the key seed and the request index, is cut again into blocks of the same sizes. We write $H_{k,i}$ for the key of request $i$, and $H_k$ where a single key is meant. The permutation baseline uses the same code space, the same public table and the same spelling rule with $h \equiv 1$. Its $B$ codes then cover $B$ types, the most frequent types together with every single-byte token, so it spells fewer types than \ours{}, and its key permutes the codes among these types.

\noindent\textbf{Compilation and decryption.} Let $E$ and $W$ be the input and output rows of the plaintext model, as in \Cref{prop:compile}. For every code $c$ of a type $x$, the adapter sets $E'[c] = E[x]$ and $W'[c] = W[x]$ and adds the output bias $-\log h(x)$. Every other output receives a bias of $-10^4$ in place of $-\infty$, except the special and added tokens, whose bias is $0$. A model with tied input and output embeddings is untied first. The adapter stores the index map from codes to types and the bias vector. An endpoint that applies the index map loads this adapter, and an endpoint that loads only plain weights receives the compiled code rows instead. Architectures whose output layer has no bias, such as Qwen2 and Llama, need an output-bias parameter added to that layer, because both the term $-\log h$ and the mask live there (\Cref{prop:compile}). Keeping the mask but dropping the term $-\log h$ costs utility, RR \res{abl-rr-nobias}\% against \res{abl-rr-full}\% on Qwen2.5-7B (\Cref{tab:ablation}). At a serving temperature $\vartheta$, the client compiles the bias as $-\vartheta\log h(x)$, which keeps the type marginals exact, while greedy decoding and top-p or top-k truncation rank single codes rather than types, so \ours{} decodes by sampling. Greedy decoding emits one fixed code per type, since all codes of a type carry the same logit, and turns the response stream into a permutation, so sampling is a security requirement as well as an exactness one, condition~(R2) of \Cref{app:leakage}. Special tokens and the chat template stay in plaintext, and only the message contents are encrypted. Template text that the tokenizer splits into code tokens is then read by the compiled model as the types these codes stand for. This concerns the default system prompt that the Qwen2.5 template inserts when a request has no system message, 10 of whose 16 tokens are codes, and the date header of the Llama 3.1 template, which holds 5 codes. On these two families the benchmark inputs satisfy the hypothesis of \Cref{prop:compile} only outside this template text, and the reported RR includes its effect. Encrypting this template text instead changes RR by at most \res{et-delta-absmax} points for either scheme on Qwen2.5-7B, Qwen2.5-14B and Llama-3.1-8B, against the RR of \Cref{tab:app-grid}. The tables in our experiments keep the plaintext template, but a deployment encrypts the template text that falls in the code space under the request key, at the RR change just given, which the response condition~(R1) of \Cref{app:leakage} requires. Utility depends on the key only through template text in the code space. Under three keys the RR of \ours{} on Qwen2.5-7B is \res{x15-rr-ours-min}\% to \res{x15-rr-ours-max}\% and that of the permutation \res{x15-rr-perm-min}\% to \res{x15-rr-perm-max}\% (spreads of \res{x15-spread-ours} and \res{x15-spread-perm} points before rounding), most of the spread from GSM8K under sampling, and rerunning one key with the final code moves them by at most \res{x15-drift-absmax} points. Decryption maps every returned code to its type, decodes the types with the tokenizer and drops every returned id that is not a code.

\noindent\textbf{Round trip.} We encrypt every test text, Magpie rows cut at the length limit included, under its own per-request key, decrypt it and compare the result with the tokenizer's own round trip, which decodes the encoding of the text. The two differ on \res{rt-cipher-failures} of the \res{rt-texts} texts. On \res{rt-nfc} WildChat texts, the tokenizer's own round trip already changes the input, and decryption returns the same changed text.

\noindent\textbf{Public tables and corpora.} The general table counts 233{,}587 rows of general instruction text that Qwen2.5-7B-Instruct generated with the Magpie recipe~\citep{xu2025magpie}. These rows hold 126.4 million tokens under the Qwen2.5 tokenizer, and every model counts them with its own tokenizer. A hash of the row index splits each test corpus other than Magpie into two halves. The Magpie test requests come from a separate Qwen2.5-7B-Instruct Magpie sample that shares no row with the general table. The public half serves as the observer's own sample and as the domain table of \ours{}, and the test half supplies the test requests. A request joins the instruction, its input and the response with newlines. For WildChat and OASST2, the instruction is the first user turn and the response the first assistant reply, the best-ranked one for OASST2. We keep the English WildChat conversations that are not toxic, not redacted and have no turn flagged by the moderation model, and the English OASST2 messages that are not deleted, not rejected in review and have every harm label below 0.5. Of the Magpie rows we keep those whose generation finished on its own rather than at the length limit. These filters precede the hash split and apply to every scheme alike. A second hash split of each public half yields five development slices. The sixth, for Magpie, comes from a separate Magpie sample that Qwen3-4B-Instruct-2507 generated, split into a public part and a test part. The public halves hold 7{,}505 rows of Dolly, 26{,}001 of Alpaca, 10{,}011 of CodeAlpaca, 29{,}115 of WildChat and 2{,}621 of OASST2. The Magpie test slice takes the general table as its own domain table.

\begin{algorithm}[t]
\caption{Allocation, spelling and a per-request key}
\label{alg:allocation}
\begin{algorithmic}[1]
\REQUIRE public table $T$, $K$, code space $\C$ with $B = |\C|$, $\alpha$, key seed $k$, request index $i$
\STATE \COMMENT{public allocation, the same for every request}
\STATE $\VK \gets$ the $K$ most frequent types of $T$ and every single-byte token
\FOR{every type $u \notin \VK$}
\STATE $s(u) \gets$ fewest covered pieces whose bytes concatenate to $u$, ties to the smaller summed $\log(1 + \mathrm{rank})$
\ENDFOR
\FOR{every $x \in \VK$}
\STATE $w(x) \gets 1 + {}$ count of $x$ in $T$ ${} + \sum_{u \notin \VK}$ (count of $u$ in $T$) $\times$ (occurrences of $x$ in $s(u)$)
\ENDFOR
\STATE $e \gets$ largest-remainder rounding of the shares $(B - |\VK|)\, w(x)^{\alpha} / \sum_{v \in \VK} w(v)^{\alpha}$
\STATE $h(x) \gets 1 + e(x)$ for every $x \in \VK$
\STATE \COMMENT{per-request key, redrawn for every request}
\STATE draw a uniform random order of the $B$ codes, seeded by $k$ and $i$
\STATE cut this order into consecutive blocks of sizes $h(x)$, in the order of $\VK$
\STATE $H_{k,i}(x) \gets$ the block of $x$, for every $x \in \VK$
\STATE \textbf{return} $H_{k,i}(x)$ for every $x \in \VK$, and $s$
\end{algorithmic}
\end{algorithm}

\section{Attack Suite}\label[appendix]{app:attacks}

\noindent\textbf{Observer.} The observer of \Cref{sec:problem} knows the method, the code space $\C$, the public table $T$, the spelling rule and the homophone counts $h$. Its prior concatenates the following public sources: the training split of DailyDialog~\citep{li2017dailydialog} with 11{,}118 conversations, the 233{,}587 rows of general instruction text that build the general instruction table, and the public half of the attacked corpus, the same text that builds the domain table of that corpus. Magpie has no public half, because its domain table is the general table. The observer therefore knows both tables. Content tokens are the tokens whose type lies outside the 300 most frequent types of this prior. For ciphers that spell uncovered types, we rank the types on the prior text after spelling it. Leakage is therefore counted on the tokens each scheme transmits: a spelled word contributes only its pieces that rank outside the 300 most frequent types, and AlienLM is scored on its own token ids.

\noindent\textbf{HMM decipherment (D).} D treats the plaintext types as the hidden states of a hidden Markov model (HMM) and the codes as its emissions. The hidden states are the 6{,}000 most frequent types of the prior, one state that stands for all rarer types and that the attack never outputs as a guess, and a start state. The transitions follow a bigram model of the prior with absolute discounting of 0.75, interpolated with the unigram model. The emission probability of each code given each state is learned by expectation maximization (EM). Each code starts with the 6 types $x$ whose expected code count, the stream length times the prior probability of $x$ divided by $h(x)$, best fits the count of the code under the Poisson deviance, each weighted by its fit. Before the first E-step and after every later E-step, the attack refreshes the candidates of each code to 24 types. It keeps the 12 best by posterior mass and fills the rest by a score that combines the expected bigram fit of the neighboring positions with the deviance. EM runs for 12 iterations of scaled forward-backward, and each position decodes to its most probable state. We chose these settings on a development key that no reported number uses. D is a homophonic decipherer: its hidden states are plaintext types and its emissions are codes, so it assigns many codes to one type, and its initialization and candidate refresh use the public counts $h$ and bigram context.

\noindent\textbf{Homophone-aware observers.} The merge observers embed every code by its left and right neighbor codes with positive pointwise mutual information and a truncated SVD, then cluster the codes into groups whose sizes respect the public counts $h$. They merge each group into one symbol and run D on the merged stream: once with the public $h$ (M1), once with $h = 1$ (M0), and once decoding the clusters by their sizes (Csize). At fixed lifetimes, where codes repeat more, a second round re-embeds with the round-1 cluster labels as contexts, giving M1r2, M0r2 and Csizer2. These settings were tuned on a development slice under a development key. The trigram lattice D3 keeps the 8 best candidate types per code from D and runs EM of a second-order HMM on that lattice, with an absolute-discount trigram of the prior interpolated with the bigram, decoded by posterior.

\noindent\textbf{LLM decoder.} This attack applies LLM-guided decipherment in the style of \citet{kambhatla2018neural}. A beam search (beam width 8) explores plaintext paths and partial keys. Each hypothesis is scored by the log-probability that Qwen2.5-7B-Instruct assigns each type in its request context under the exact homophonic model: a code keeps its type within a request, a type~$x$ takes at most $h(x)$ codes, and known pairs are fixed. The score also adds, at every position, the log emission probability that D learned by EM. Candidates at a position are the type already given to its code, or else the candidates of D, with D's state for rarer types replaced by the 4 covered types outside D's states that the LLM ranks highest, plus the 8 covered types the LLM ranks highest for a new code. We chose the 8 extra candidates on a development key (one that no reported number uses) as the variant that recovered the most from \ours{} there. Under per-request keys each request is decoded alone. At a fixed lifetime all requests are decoded together, then two rounds of hard EM re-estimate the emission from the decoded pairs and re-decode, and we score both the final key (every code mapped to one type) and the last decoding, keeping the better.

\noindent\textbf{Adaptive attack.} The adaptive observer of \Cref{sec:problem} encrypts text of its own choosing under keys it draws itself and trains a decoder on the result~\citep{tramer2020adaptive}. Its training text comes from the same public sources as the observer's prior: DailyDialog, the general instruction text and the public half of each corpus. A training text is dropped when it matches a test request exactly, or when at least half of the distinct 13-token shingles (Qwen3 tokens of the normalized query) of either one appear in the other.

The decoder sees each position through a label-free view: the code is replaced by the rank of its first appearance in its window of at most 2{,}048 positions, which does not change when the code labels are permuted. The public counts $h$ are given, so the same trained model serves every key of a family (\Cref{prop:key}). Known positions carry the known type, and at a fixed lifetime the counts each code has accumulated in the stream are provided. The model is Qwen3-8B-Base with a rank-64 LoRA adapter, trained on the cross-entropy loss at unknown positions. Each training example is a window of text encrypted under a fresh key drawn by the observer, with a mixture of known-plaintext settings.

Training runs in two stages. Stage~A trains on the general table's text, encrypted under fresh keys drawn by the observer. Stage~B makes one pass over each corpus's domain text under its own public table, again encrypted with fresh keys of that scheme. The training budget is the same for every key-based scheme: the same model, adapter rank, learning rate, step cap and stopping rule~\citep{gohr2019speck}. The decoder is Qwen3-8B-Base with a rank-64 LoRA adapter, trained with AdamW at learning rate $2\times10^{-4}$ on windows of at most 2{,}048 positions. The first stage trains on public general-domain text for at most 3{,}468 optimizer steps and stops early once two consecutive development checks each gain less than 0.2 points. The second stage makes one pass over at most $5\times10^{6}$ tokens of public in-domain text. The first stage of each scheme ran on four GPUs in under three hours. All settings were chosen on development slices under one development key and frozen before any test run.

Decoding pools the per-position type posteriors by code: positions that share a code produce one score per candidate type. An assignment step maps codes to types under the public counts $h$, so a type~$x$ receives at most $h(x)$ codes. The decoder runs alone (Q), with the codes it confidently assigns to one type merged into one symbol before D (QD) or D3 (QD3), and as the candidate set of the LLM decoder, alone or joined with D's candidates (LQ). At a fixed lifetime the model re-reads the stream after incorporating its own high-confidence assignments as inferred hints. For AlienLM the observer draws uniform bijections over its vocabulary as training keys, which the label-free view cannot distinguish from its released keys (\Cref{prop:key}).

\noindent\textbf{Known plaintext.} D+E1 knows the first 16 tokens of every request. D+E2 knows each position with probability $q = 0.01$, and the known positions are the same for every key and every scheme. A known pair fixes the candidate of its code to the known type, and the attack ignores a code that known pairs show with two different types. Look-up then gives every unknown position whose code a known pair revealed the revealed type, also when this type lies outside the states of the HMM. For an involution key, the mirror variants of \Cref{cor:involution} add, for every known pair of a type $x$ and its code $c$, the pair of the code $x$ and the type $c$. An observer who knows more plaintext, such as a long shared system prompt, learns more codes, and \Cref{cor:perrequest} gives the resulting look-up share for any number of known tokens.

\noindent\textbf{Traffic per key.} Under per-request keys, we take the first 300 requests of each test half, encrypt each request under its own key and attack it on its own. Under a fixed lifetime, one key encrypts the requests in order until it has carried $N$ tokens on the wire, and the attack reads them as one stream that keeps the request boundaries, so a scheme that spells more types fits slightly fewer requests into one lifetime. On the Qwen tokenizer, the lifetimes are $N = 3\times10^3$, $10^4$, $3\times10^4$, $10^5$ and $3\times10^5$ for \ours{} and the permutation under the domain tables, $N = 3\times10^3$, $10^4$ and $3\times10^4$ under one general table, and $N = 10^4$, $3\times10^4$, $10^5$ and $3\times10^5$ for the released keys of AlienLM~\citep{alienlm2026}. On the Llama 3.1 tokenizer, they are $N = 3\times10^3$, $10^4$ and $3\times10^4$ for \ours{} and the permutation and $N = 10^4$, $3\times10^4$ and $10^5$ for the released keys. We attack the released keys on the token ids that AlienLM's released code sends, its lossless transport.

\noindent\textbf{Leakage.} Leakage is the number of content tokens at unknown positions that an attack decodes correctly, divided by the number of all content tokens at unknown positions, pooled over the requests of a corpus, so each request counts by its unknown content tokens. We compute this share per key seed and average it over the three seeds, or take it on the single released key. The three seeds vary only the key: the 300 requests and the lifetime streams are the same for every seed. This pooled share is how we estimate $R$ of \Cref{sec:problem} over a corpus. The standard suite is D, D3, the merge observers (M1, M0, Csize and, at fixed lifetimes, M1r2, M0r2, Csizer2) and the LLM decoder, each under ciphertext alone, known openers and a random known share, with mirror variants on each involution key. The strongest attack is the maximum over the standard suite and the adaptive attack, after averaging over key seeds. In \Cref{tab:app-security}, the rows below the light rule of each scheme, at every lifetime and under the general table, use the D suite (D, D+E1, D+E2).

\noindent\textbf{Frequency matching.} This attack ranks the codes by their count in the ciphertext, ranks the types of the prior by their count in the prior, and matches the two lists rank by rank. We run it alone and refined with co-occurrence vectors against 100 anchor codes. On AlienLM's released full key, it decodes at most \res{leak-alienlm-o1}\% of the content tokens on the six corpora, at up to $10^5$ tokens per key.

\noindent\textbf{Bounds and suites.} Merging the true homophone groups and then running D, the oracle merge, is a reference rather than an attack, because it assumes the observer already knows which codes belong to the same type. A Bayes-optimal observer told these groups bounds every observer of \ours{} (\Cref{cor:oracle}), and the oracle merge is one estimate of that bound from below, since D is not Bayes-optimal, so a stronger decoder can exceed it. The oracle merge reaches \res{oracle-ours-req-min}\% to \res{oracle-ours-req-max}\% per request and \res{oracle-ours-3e4-min}\% to \res{oracle-ours-3e4-max}\% at $3{\times}10^4$ tokens, and it reaches the permutation's level on \res{oracle-above-perm-req} corpus per request and \res{oracle-above-perm-3e4} at $3{\times}10^4$. The realistic merge attacks add at most \res{suite-gain-ours-req-max} points per request and \res{suite-gain-ours-3e4-max} at $3{\times}10^4$ over D, so the margin between \ours{} and the permutation rests on the observer not recovering the homophone groups. D3 and the merge observers raise the permutation by \res{suite-gain-perm-3e4-min} to \res{suite-gain-perm-3e4-max} points at $3{\times}10^4$, entirely through D3, since merging is the identity for a permutation ($h \equiv 1$). Under D and D3 alone for both schemes, the rows of \Cref{tab:app-security} so marked, \ours{} leaks \res{ss-ours-req-min}\% to \res{ss-ours-req-max}\% per request against \res{ss-perm-req-min}\% to \res{ss-perm-req-max}\%, and \res{ss-ours-3e4-min}\% to \res{ss-ours-3e4-max}\% at $3{\times}10^4$ against \res{ss-perm-3e4-min}\% to \res{ss-perm-3e4-max}\%. On AlienLM's released full key, which is an involution, the strongest attack is a mirror variant, \res{alienlm-mirror-gain-min} to \res{alienlm-mirror-gain-max} points above the best non-mirror one.

\noindent\textbf{Attack budget and coverage.} We test larger attack budgets on WildChat and CodeAlpaca: $T = 15{,}000$ explicit states, 48 candidate types per code for D (D3 keeps its 8), and 30 EM iterations for D and D3, each alone. The leakage of \ours{} changes by at most \res{x14-ours-delta-max} points and that of the permutation rises by up to \res{x14-perm-delta-max}. The share of unknown content tokens whose type lies outside the explicit states, which D cannot output, is \res{ceil-ours-t6k-min}\% to \res{ceil-ours-t6k-max}\% for \ours{} and \res{ceil-perm-t6k-min}\% to \res{ceil-perm-t6k-max}\% for the permutation at $T = 6{,}000$, over per-request keys, $3{\times}10^4$ tokens and every known-plaintext setting. At $T = 15{,}000$ it is at most \res{ceil-ours-t15k-max}\% for \ours{} against \res{ceil-perm-t15k-min}\% to \res{ceil-perm-t15k-max}\% for the permutation, so the low recovery of \ours{} is not a coverage effect.

\vspace{-6pt}
\section{Protocol Check}\label[appendix]{app:protocol}

\noindent\textbf{Evaluation protocol.} We reimplement the chat protocol of lm-eval 0.4.7~\citep{gao2024lmeval}, because compiled tables need the log-sum-exp scoring of homophones, with the options \texttt{-{}-apply\_chat\_template} and \texttt{-{}-fewshot\_as\_multiturn}. The number of shots is 5 for MMLU, 25 for ARC, 10 for HellaSwag, 5 for WinoGrande, 0 for TruthfulQA and 5 for GSM8K. The metrics are accuracy and, for GSM8K, flexible exact match, computed on the full test or validation sets. A candidate answer scores the summed log-probability of its tokens, and under a homophonic code each token counts as the log-sum-exp of the log-probabilities over the codes of its type. All runs use Hugging Face Transformers in bfloat16, and the Qwen3 models run without thinking.

\noindent\textbf{GSM8K decoding.} GSM8K generates at most 256 new tokens for every method and for the plain model. On Qwen2.5-7B under pure sampling, this limit cuts off \res{gsm-trunc-plain}\% of the plain model's answers, \res{gsm-trunc-perm}\% of the compiled permutation's and \res{gsm-trunc-ours}\% of \ours{}'s, because the compiled models generate slightly more tokens per answer. The cap therefore cuts more compiled answers than plain ones and counts against the compiled arms. Every method, AlienLM's two released checkpoints included, and the plain model sample at temperature 1 with top-p 1 and no top-k, because exact compilation holds for untruncated sampling (\Cref{prop:compile}), so RR compares sampled scores with sampled scores. Each model keeps the other settings of its shipped generation configuration, which for Qwen2.5 include a repetition penalty of 1.05, applied to the plain and the compiled runs alike. With GSM8K decoded at temperature 1 or 0.7, each with and without this penalty and each against a plain run decoded the same way, the seven-task RR of \ours{} on Qwen2.5-7B stays between \res{rr-ours-q7-rp1}\% and \res{rr-ours-q7}\%. The rank-64 readers on Qwen2.5-7B decode greedily, and their RR divides by the greedy plain run. Under AlienLM's own greedy protocol, AlienLM reaches an RR of \res{rr-alienlm-q7-greedy}\% and SentinelLM \res{rr-sentinel-q7-greedy}\%, against \res{rr-ours-q7-greedy}\% for \ours{} and \res{rr-perm-q7-greedy}\% for the exact permutation, so the order is the same under matched greedy decoding. The check against AlienLM below uses greedy decoding.

\noindent\textbf{Transport and the better plain run.} The Llama 3.1 chat templates trim message content, and the Phi tokenizers strip whitespace next to special tokens. On the text path, the first code of every message therefore loses its leading space. These models send token ids instead, with every message content tokenized on its own. RR divides by the better of the two plain runs, over text or over ids, because the text path scores the trailing whitespace of the template together with the answer. On Qwen, the two paths give identical ids.

\section{Sanitizer Adaptation}\label[appendix]{app:sanitizers}

\noindent\textbf{Mechanisms on the model's own tokens.} We reimplement both sanitizers from the equations of their papers and apply them to the tokens of the target model. SanText~\citep{santext2021} treats every token as sensitive and replaces a token $x$ by a token $x'$ drawn from all candidates with probability proportional to $\exp(-\epsilon\, d(x, x')/2)$, where $d$ is the Euclidean distance between the input-embedding rows of the target model. CusText~\citep{custext2023} partitions the vocabulary into disjoint groups of similar tokens, and every token of a group uses the whole group as its output set. We use a per-token variant: $x'$ is drawn from the 20 tokens most cosine-similar to $x$, $x$ included, with probability proportional to $\exp(\epsilon\, u/2)$, where $u$ is the cosine similarity min-max normalized within the set of $x$. For both, the candidates are all tokens except the special and added ones. We take the embeddings from the same model so that every replacement is a near neighbor in the embedding space that the model itself reads.

\noindent\textbf{What is sanitized.} The sanitizers rewrite every message content of the prompt, which covers the task description, the exemplars and the question. The answer options are scored in plaintext and the model answers in plaintext, which is the setting most favorable to the utility of the sanitizers.

\noindent\textbf{Budgets and leakage.} We chose the budgets on development text before any utility run, taking for each sanitizer the budgets whose share of tokens sent unchanged comes closest to 0.25, 0.5 and 0.75: $\epsilon \in \{18, 20, 24\}$ for SanText and $\epsilon \in \{4, 7, 10\}$ for CusText. Leakage is the share of content tokens sent unchanged on the first 2,000 requests of each test corpus, where the frequency order of the general table defines the content tokens. This share is a lower bound, because it treats every replaced token as not leaked. Because each token is replaced independently of its request, this share varies by at most \res{kept-spread-max} points across the six corpora at every budget.

\section{Full Results}\label[appendix]{app:results}

\Cref{tab:app-grid} breaks the utility of \Cref{tab:grid} down by task. On the Qwen tokenizers, the loss of \ours{} relative to the plain model concentrates on ARC-E, ARC-C and HellaSwag. On the other tokenizers, GSM8K drops as well. Compilation is exact on covered types (\Cref{prop:compile}), and raising $K$ covers more of the spelled words and lifts RR on Qwen2.5-7B from \res{rr-ours-q7}\% at $K = 15{,}000$ to \res{kcurve-rr-35k}\% at $K = 35{,}000$ (\Cref{sec:ablation}), so the loss tracks coverage.

\begin{table*}[t]
\centering
\caption{\textbf{Per-task scores on every model.} Seven tasks in the lm-eval 0.4.7 chat protocol (GSM8K sampled), the plain model, the exact permutation and \ours{} with $K$ scaled to each tokenizer's code budget, all on the transport of the better plain run, with RR relative to that run and computed from unrounded scores. Spelled: the share of wire tokens that are spelled pieces under the model's \ours{} cipher, pooled over the seven tasks. The binomial standard error of a plain score, $\sqrt{p(1-p)/n}$, is at most \res{task-se-max} points, and at most \res{gsm-se} on GSM8K ($n{=}1{,}319$).}
\label{tab:app-grid}
\providecolor{oursbg}{HTML}{E2EAF6}\providecolor{groupbg}{HTML}{EDEEF1}
\small
\setlength{\tabcolsep}{3pt}
\begin{tabular}{llccccccccrr}
\toprule
 & & \multicolumn{8}{c}{\textbf{Score (\%)} $\uparrow$} & & \textbf{Spelled} \\
\cmidrule(lr){3-10}
\textbf{Model} & \textbf{Method} & \textbf{MMLU} & \textbf{ARC-E} & \textbf{ARC-C} & \textbf{HellaSwag} & \textbf{WinoGr.} & \textbf{TruthfulQA} & \textbf{GSM8K} & \textbf{Mean} & \textbf{RR} $\uparrow$ & \textbf{(\%)} \\
\midrule
Qwen3-4B & Plain & 72.2 & 82.4 & 58.4 & 40.1 & 59.0 & 39.0 & 73.6 & 60.7 & 100.0 &  \\
 & Permutation & 71.8 & 79.1 & 56.4 & 39.1 & 62.0 & 36.8 & 73.2 & 59.8 & 98.5 &  \\
 & \textbf{\ours{}} & 71.1 & 59.0 & 46.6 & 33.7 & 59.9 & 36.5 & 68.8 & 53.7 & 88.5 & 21.2 \\
\midrule
Phi-4-mini & Plain & 67.7 & 84.9 & 57.2 & 54.6 & 69.7 & 31.6 & 78.5 & 63.4 & 100.0 &  \\
 & Permutation & 67.1 & 84.4 & 57.3 & 53.8 & 69.9 & 29.6 & 76.1 & 62.6 & 98.7 &  \\
 & \textbf{\ours{}} & 63.3 & 62.0 & 44.9 & 46.2 & 64.9 & 29.7 & 63.2 & 53.5 & 84.3 & 13.9 \\
\midrule
Qwen2.5-7B & Plain & 73.6 & 83.7 & 57.3 & 59.7 & 61.4 & 47.5 & 71.4 & 64.9 & 100.0 &  \\
 & Permutation & 72.6 & 80.4 & 56.0 & 57.3 & 66.1 & 44.8 & 69.8 & 63.9 & 98.4 &  \\
 & \textbf{\ours{}} & 71.9 & 61.7 & 45.7 & 47.2 & 64.2 & 43.5 & 67.9 & 57.4 & 88.5 & 21.2 \\
\midrule
OLMo-2-7B & Plain & 60.4 & 84.4 & 57.3 & 62.1 & 64.6 & 40.1 & 79.4 & 64.1 & 100.0 &  \\
 & Permutation & 59.0 & 79.7 & 54.9 & 59.4 & 71.7 & 37.9 & 74.2 & 62.4 & 97.4 &  \\
 & \textbf{\ours{}} & 54.8 & 55.9 & 43.7 & 50.0 & 67.4 & 36.7 & 51.9 & 51.5 & 80.4 & 21.9 \\
\midrule
Qwen3-8B & Plain & 71.9 & 84.3 & 61.8 & 47.7 & 61.4 & 36.2 & 77.9 & 63.0 & 100.0 &  \\
 & Permutation & 71.9 & 80.8 & 59.2 & 45.9 & 66.7 & 33.8 & 75.7 & 62.0 & 98.4 &  \\
 & \textbf{\ours{}} & 71.2 & 59.7 & 47.4 & 38.3 & 66.1 & 36.2 & 75.4 & 56.3 & 89.4 & 21.2 \\
\midrule
Llama-3.1-8B & Plain & 68.8 & 85.8 & 61.9 & 60.8 & 76.2 & 39.7 & 75.4 & 66.9 & 100.0 &  \\
 & Permutation & 67.8 & 80.7 & 58.2 & 57.3 & 75.5 & 31.8 & 71.3 & 63.2 & 94.5 &  \\
 & \textbf{\ours{}} & 65.8 & 55.7 & 44.3 & 47.0 & 69.1 & 33.4 & 47.2 & 51.8 & 77.3 & 21.1 \\
\midrule
Qwen2.5-14B & Plain & 78.8 & 90.5 & 71.9 & 71.5 & 65.6 & 55.7 & 72.6 & 72.4 & 100.0 &  \\
 & Permutation & 78.4 & 85.8 & 66.6 & 67.6 & 74.4 & 55.6 & 75.2 & 71.9 & 99.4 &  \\
 & \textbf{\ours{}} & 78.1 & 66.4 & 53.8 & 54.0 & 71.3 & 50.4 & 73.6 & 64.0 & 88.4 & 21.2 \\
\midrule
Phi-4 & Plain & 80.7 & 89.5 & 66.6 & 65.3 & 76.3 & 40.1 & 82.3 & 71.5 & 100.0 &  \\
 & Permutation & 80.2 & 83.1 & 63.5 & 61.6 & 76.0 & 38.1 & 78.8 & 68.7 & 96.1 &  \\
 & \textbf{\ours{}} & 78.4 & 58.6 & 48.2 & 50.9 & 71.7 & 39.9 & 54.7 & 57.5 & 80.3 & 21.9 \\
\bottomrule
\end{tabular}
\end{table*}

\noindent\textbf{One serving system.} One serving system runs every condition of \Cref{thm:leakage} at once: the chat template is encrypted, the endpoint samples exactly at temperature~1 with no truncation, penalty, log-probabilities or stop strings, every request gets a fresh key from secret coins, and the compiled Qwen2.5-7B generates the responses (at most 512 new tokens, batches of 16 requests under 16 keys). On the first 300 test requests of each corpus, all attacks then run on each request with its generated response. \ours{} leaks 8.2\% to 11.5\% (mean 10.0\%), against 8.6\% to 14.7\% with the reference responses, and the permutation 28.4\% to 81.2\% (mean 50.2\%). Under the same serving settings RR is 88.4\% for \ours{} and 99.3\% for the permutation. Per request, key compilation takes 0.066~s and installation 0.1~ms, the first token arrives in 0.097~s, and end-to-end time is 1.01 times the plain model's. 

\Cref{tab:app-security} reports the leakage on every corpus for each key lifetime, under the domain tables and under one general table.
Under the domain tables, leakage at $3\times10^5$ tokens per key is higher than at $3\times10^3$ for every scheme on every corpus, and it rises at every step except one: \ours{} on WildChat drops from \res{leak-ours-3e3-wildchat}\% at $3\times10^3$ tokens to \res{leak-ours-1e4-wildchat}\% at $10^4$ before rising again. The released keys rise from $10^4$ to $3\times10^5$. \ours{} leaks least at every lifetime on every corpus, under the domain tables and, up to $3\times10^4$ tokens, under one general table. At $3\times10^5$ tokens the gap narrows, so a key that serves many requests should rotate within about $10^5$ tokens, a limit set by the narrowing gap to the permutation rather than by an absolute leakage level, assuming a public table from the traffic's domain. Absolute leakage still grows with the lifetime, which is why \Cref{sec:main} recommends one key per request. The domain table lowers the leakage of \ours{} at every lifetime measured under both tables, from one key per request to $3\times10^4$ tokens, on every corpus other than Magpie, whose domain is the general table, and most for CodeAlpaca at $3\times10^4$ tokens (\res{dom-vs-gen-ca-3e4-dom}\% against \res{dom-vs-gen-ca-3e4-gen}\%, both under the D suite).

\begin{table*}[t]
\centering
\caption{\textbf{Leakage on every corpus, over key lifetimes and public tables.} Share of the content tokens the observer was not given that the strongest of our attacks recovers (\%), mean of three key seeds for \ours{} and the permutation, the single released key for AlienLM and SentinelLM. Per request: 300 requests, each under its own key. Fixed lifetimes: the tokens on the wire that one key carries. Domain tables: each corpus's public half (Magpie uses the general table, its own domain). One general table: the general instruction table for every corpus. SentinelLM: AlienLM's released checkpoint of its SentinelLM baseline, a random bijection. For each scheme, the rows above the light rule give the maximum over the standard suite and the adaptive attack, run per request and at $3{\times}10^4$ tokens per key. All other rows give the D suite (D, D+E1, D+E2), run at every lifetime.}
\label{tab:app-security}
\providecolor{oursbg}{HTML}{E2EAF6}\providecolor{groupbg}{HTML}{EDEEF1}
\small
\renewcommand{\arraystretch}{1.1}
\begin{tabular}{llrrrrrr}
\toprule
 & & \multicolumn{6}{c}{\textbf{Leakage (\%)} $\downarrow$} \\
\cmidrule(lr){3-8}
\textbf{Scheme} & \textbf{Key lifetime} & \textbf{Magpie} & \textbf{Dolly} & \textbf{Alpaca} & \textbf{CodeAlp.} & \textbf{WildChat} & \textbf{OASST2} \\
\midrule
\rowcolor{groupbg}\multicolumn{8}{c}{\textit{Domain tables}} \\
\textbf{\ours{}} & per request & 10.5 & 8.6 & 9.8 & 14.7 & 10.4 & 9.8 \\
 & $3{\times}10^4$ & 48.7 & 27.8 & 52.3 & 77.6 & 13.1 & 42.2 \\
\cmidrule(lr){2-8}
 & per request & 2.1 & 3.6 & 3.0 & 1.8 & 2.4 & 3.3 \\
 & $3{\times}10^3$ & 1.2 & 3.5 & 4.8 & 3.4 & 2.6 & 4.7 \\
 & $10^4$ & 1.9 & 4.7 & 7.0 & 4.7 & 2.3 & 5.1 \\
 & $3{\times}10^4$ & 3.9 & 9.0 & 13.7 & 9.5 & 2.9 & 7.5 \\
 & $10^5$ & 11.7 & 21.1 & 36.8 & 25.4 & 5.7 & 18.4 \\
 & $3{\times}10^5$ & 63.1 & 49.8 & 68.0 & 56.9 & 29.3 & 52.7 \\
\cmidrule(lr){1-8}
Permutation & per request & 69.7 & 25.3 & 31.8 & 70.8 & 28.4 & 40.2 \\
 & $3{\times}10^4$ & 97.1 & 77.7 & 88.6 & 95.7 & 65.6 & 87.3 \\
\cmidrule(lr){2-8}
 & per request & 6.3 & 9.0 & 8.5 & 8.1 & 6.9 & 8.9 \\
 & $3{\times}10^3$ & 8.2 & 11.4 & 20.8 & 27.8 & 7.1 & 15.1 \\
 & $10^4$ & 16.9 & 18.3 & 29.8 & 41.5 & 8.7 & 21.1 \\
 & $3{\times}10^4$ & 33.6 & 28.5 & 41.1 & 56.4 & 14.5 & 29.4 \\
 & $10^5$ & 54.1 & 44.5 & 61.8 & 65.0 & 26.7 & 45.7 \\
 & $3{\times}10^5$ & 66.6 & 61.6 & 74.5 & 73.9 & 45.4 & 60.2 \\
\midrule
\rowcolor{groupbg}\multicolumn{8}{c}{\textit{One general table}} \\
\textbf{\ours{}} & per request & 2.1 & 4.3 & 3.8 & 2.9 & 6.5 & 3.6 \\
 & $3{\times}10^3$ & 1.2 & 6.4 & 6.5 & 8.8 & 3.6 & 5.6 \\
 & $10^4$ & 1.9 & 8.0 & 10.4 & 20.2 & 3.4 & 5.9 \\
 & $3{\times}10^4$ & 3.9 & 17.8 & 20.7 & 41.3 & 6.1 & 9.0 \\
\cmidrule(lr){1-8}
Permutation & per request & 6.3 & 9.4 & 8.4 & 8.2 & 11.2 & 8.1 \\
 & $3{\times}10^3$ & 8.2 & 12.2 & 21.9 & 25.1 & 7.3 & 17.1 \\
 & $10^4$ & 16.9 & 20.8 & 29.0 & 43.5 & 9.8 & 21.1 \\
 & $3{\times}10^4$ & 33.6 & 31.0 & 40.4 & 58.8 & 23.3 & 25.9 \\
\midrule
\rowcolor{groupbg}\multicolumn{8}{c}{\textit{Released keys}} \\
AlienLM & $3{\times}10^4$ & 97.4 & 78.5 & 88.2 & 96.2 & 65.3 & 84.6 \\
\cmidrule(lr){2-8}
 & $10^4$ & 17.6 & 20.9 & 32.7 & 47.4 & 10.6 & 22.9 \\
 & $3{\times}10^4$ & 36.7 & 31.1 & 44.5 & 61.9 & 16.5 & 30.6 \\
 & $10^5$ & 56.4 & 46.7 & 64.6 & 70.4 & 29.6 & 48.4 \\
 & $3{\times}10^5$ & 68.3 & 64.7 & 77.4 & 78.2 & 46.3 & 62.0 \\
\cmidrule(lr){1-8}
SentinelLM & $3{\times}10^4$ & 97.4 & 78.7 & 88.2 & 96.2 & 65.3 & 84.7 \\
\cmidrule(lr){2-8}
 & $10^4$ & 15.6 & 18.3 & 29.1 & 42.8 & 8.8 & 21.2 \\
 & $3{\times}10^4$ & 33.9 & 27.9 & 40.5 & 58.3 & 14.5 & 26.7 \\
 & $10^5$ & 54.2 & 43.6 & 61.2 & 66.2 & 26.4 & 45.1 \\
 & $3{\times}10^5$ & 66.6 & 60.5 & 73.9 & 74.3 & 43.5 & 58.4 \\
\bottomrule
\end{tabular}
\end{table*}

\Cref{tab:app-t3} repeats this on the Llama 3.1 tokenizer: \ours{} again leaks least at every lifetime measured for it, on both corpora, Magpie and WildChat.

\begin{table}[t]
\centering
\caption{\textbf{Leakage on the Llama 3.1 tokenizer over key lifetimes.} Leakage (\%), D suite, mean of three key seeds for \ours{} and the permutation, each released key on its own. Full key: AlienLM's released single-user Llama 3 key. Keys 1 and 2: two of AlienLM's released multi-tenant Llama 3 keys. All three are exact involutions, so the D suite includes the mirror variants. \ours{} with $K$ scaled to the tokenizer's code budget. Magpie uses the general Llama table, WildChat its public half.}
\label{tab:app-t3}
\providecolor{oursbg}{HTML}{E2EAF6}\providecolor{groupbg}{HTML}{EDEEF1}
\small
\renewcommand{\arraystretch}{1.1}
\begin{tabular}{llrr}
\toprule
 & & \multicolumn{2}{c}{\textbf{Leakage (\%)} $\downarrow$} \\
\cmidrule(lr){3-4}
\textbf{Scheme} & \textbf{Key lifetime} & \textbf{Magpie} & \textbf{WildChat} \\
\midrule
\textbf{\ours{}} & per request & 2.1 & 2.4 \\
 & $3{\times}10^3$ & 1.1 & 2.6 \\
 & $10^4$ & 2.0 & 2.7 \\
 & $3{\times}10^4$ & 4.1 & 3.0 \\
\midrule
Permutation & per request & 6.4 & 7.0 \\
 & $3{\times}10^3$ & 7.7 & 7.4 \\
 & $10^4$ & 16.4 & 9.0 \\
 & $3{\times}10^4$ & 33.2 & 14.6 \\
\midrule
AlienLM, full key & $10^4$ & 17.9 & 10.1 \\
 & $3{\times}10^4$ & 35.0 & 15.5 \\
 & $10^5$ & 55.3 & 28.6 \\
\midrule
AlienLM, key 1 & $10^4$ & 17.5 & 10.5 \\
 & $3{\times}10^4$ & 34.4 & 16.0 \\
 & $10^5$ & 55.3 & 28.8 \\
\midrule
AlienLM, key 2 & $10^4$ & 16.8 & 11.6 \\
 & $3{\times}10^4$ & 34.1 & 15.4 \\
 & $10^5$ & 55.1 & 29.2 \\
\bottomrule
\end{tabular}
\end{table}

\noindent\textbf{Known plaintext.} With more known plaintext per request, at 64 and 256 openers or 5\% and 10\% random known positions, the measured leakage follows the look-up share that \Cref{cor:perrequest} predicts within \res{sweep-gap-max} points. With 256 openers \ours{} leaks \res{sweep-ours-req-open256-min}\% to \res{sweep-ours-req-open256-max}\% per request against \res{sweep-perm-req-open256-min}\% to \res{sweep-perm-req-open256-max}\% for the permutation, and with 10\% known positions \res{sweep-ours-req-rand10-min}\% to \res{sweep-ours-req-rand10-max}\% against \res{sweep-perm-req-rand10-min}\% to \res{sweep-perm-req-rand10-max}\%. At 64 openers and 5\% known positions the ranges are \res{sweep-ours-req-open64-min}\% to \res{sweep-ours-req-open64-max}\% and \res{sweep-ours-req-rand05-min}\% to \res{sweep-ours-req-rand05-max}\% for \ours{}.

\noindent\textbf{Words.} Counting whole words instead of transmitted pieces, at $3{\times}10^4$ tokens \ours{} leaks \res{word-ours-3e4-min}\% to \res{word-ours-3e4-max}\% of unknown content words and the permutation \res{word-perm-3e4-min}\% to \res{word-perm-3e4-max}\%, at least \res{word-ratio-min} times as much. The ordering of \ours{} below the permutation, and its per-request share below one third of AlienLM's full key at $3{\times}10^4$ tokens, hold for pieces, original tokens, words, capitalized words and words with digits.

\noindent\textbf{A larger code space.} At $K = 35{,}000$ (RR \res{kcurve-rr-35k}\%), \ours{} leaks \res{leak-ours35-req-min}\% to \res{leak-ours35-req-max}\% per request, and the permutation leaks \res{ratio-perm-ours35-req-min} to \res{ratio-perm-ours35-req-max} times as much. The merge decoders of this row keep the settings tuned at $K = 15{,}000$, and the oracle merge reaches up to \res{oracle-ours35-req-max}\% per request and the permutation's level on WildChat, so the headroom statement of \Cref{app:attacks} applies to this row too.

\noindent\textbf{A mismatched table.} When the client's public table comes from another corpus (CodeAlpaca traffic under the Alpaca table, WildChat traffic under the Dolly table), both ciphers, built from that same table, leak more. The permutation's leakage over that of \ours{} falls from between \res{x16-ratio-matched-min} and \res{x16-ratio-matched-max} under the matched tables to between \res{x16-ratio-min} and \res{x16-ratio-max}, so \ours{} still leaks less in all four cells. \ours{} rises from \res{x16-ours-ca-3e4-matched}\% to \res{x16-ours-ca-3e4}\% at $3{\times}10^4$ tokens on CodeAlpaca and from \res{x16-ours-wc-req-matched}\% to \res{x16-ours-wc-req}\% per request on WildChat, where the permutation under the same table leaks \res{x16-perm-wc-req}\%. The table also sets the covered types, so the spelled stream itself changes. A public table from the traffic's domain is therefore part of the deployment, which the rotation recommendation assumes.

\noindent\textbf{Multi-turn traffic.} Three linking protocols apply when a conversation carries several user turns: (a)~a fresh key per turn with the history re-encrypted, (b)~one key per conversation with the history re-encrypted under fresh homophone draws, (c)~one key per conversation with the history resent as its cached ciphertext. The observer aligns the repeated history and merges codes it sees repeat. On \res{x2-wc-n} WildChat conversations with at least three user turns, \res{x2-six-n} of them with six, and \res{x2-oasst-n} OASST2 conversations: under~(c) \ours{} leaks as one stream of the same text, \res{x2-c-t6}\% against \res{x2-ref-t6}\% at the sixth turn and \res{x2-c-t3}\% against \res{x2-ref-t3}\% at the third on WildChat, \res{x2-oasst-c-t3}\% on OASST2. Under~(a) it leaks \res{x2-a-t3}\% at the third turn and \res{x2-a-t6}\% at the sixth, above the permutation's \res{x2-perm-t6}\% there, and under~(b) \res{x2-b-t6}\%. The permutation leaks the same under every protocol (\res{x2-perm-t3}\% at the third turn, \res{x2-oasst-perm-t3}\% on OASST2). Hence the session rule of \Cref{sec:problem}.

\noindent\textbf{Open-ended requests.} We take the first 100 test requests of each of Dolly, Alpaca and WildChat, and the plain model and \ours{} answer them at temperature~0.7 with 512 new tokens. A pairwise judge (GPT-6.2 through an API gateway) sees the request and both answers in both orders, and a disagreement between the two orders counts as a tie. The judge refused four WildChat requests, so \res{x11-n} are judged: \ours{} wins or ties in \res{x11-win-tie}\% and loses in \res{x11-loss}\%, and the losses we inspected show misspelled rare words, the cost of spelling uncovered types. \ours{} here uses each corpus's domain table and the bias $-0.7\log h$ for the serving temperature, and both arms decode with the repetition penalty off. Reference arms, added after this comparison and judged the same way against the same plain answers: a second sample of the plain model loses \res{x11b-plain2-loss}\%, the exact permutation under the general table \res{x11b-perm-loss}\%, \ours{} at $K = 35{,}000$ under the general table \res{x11b-k35-loss}\% and AlienLM's released checkpoint \res{x11b-alien-loss}\%.

Two further judges, added after the first comparison, test whether its reading depends on the judge. They are Claude Sonnet~4.6 (\texttt{claude-sonnet-4-6}) and Gemini~4 Carbon (\texttt{gemini-4-carbon}), called through the same API gateway as GPT-6.2, with the same prompt, both orders and the same tie rule, on the plain answers and every arm. Of the 300 pairs per arm, \res{x11c-n-min} to \res{x11c-n-max} receive a verdict from each judge: Gemini refused one WildChat request in both orders and every arm, and Sonnet returned a few verdicts that did not parse. Under Sonnet, \ours{} at the deployed $K$ loses \res{x11c-sonnet-loss-ours}\%, the second plain sample \res{x11c-sonnet-loss-plain2}\%, the permutation \res{x11c-sonnet-loss-perm}\%, \ours{} at $K{=}35{,}000$ loses \res{x11c-sonnet-loss-k35}\% and AlienLM \res{x11c-sonnet-loss-alien}\%. Under Gemini, the losses are \res{x11c-gemini-loss-ours}\%, \res{x11c-gemini-loss-plain2}\%, \res{x11c-gemini-loss-perm}\%, \res{x11c-gemini-loss-k35}\% and \res{x11c-gemini-loss-alien}\%. The order of the GPT-6.2 comparison holds under every judge: the second plain sample, then the permutation and \ours{} at $K = 35{,}000$ matching, then \ours{} at $K = \res{k-main}$, then AlienLM.

An earlier pilot trained rank-256 LoRA readers on Qwen3-4B, with homophone counts proportional to frequency to the power 0.7. The homophonic reader reaches RR \res{rr-learned-r256-hom}\% against \res{rr-learned-r256-bij}\% for the permutation reader, under its own protocol: pure sampling with single-turn few-shot prompts in the default evaluation mode, not the chat protocol, against its own plain run.

\Cref{fig:teaser} shows a real OASST2 test request~\citep{kopf2023oasst}, the first request of 40 to 80 plaintext tokens inside the first $3\times10^4$ tokens of the test half. The AlienLM row shows it after the released full key has carried $3\times10^4$ tokens, decoded by LQ, the strongest attack on that OASST2 cell. The \ours{} row shows it under a key compiled for this request alone, decoded by Q, the strongest attack per request on OASST2. Both attacks know the first 16 tokens of every request and apply look-up. Each of the three keys recovers 1 of the 13 content tokens.

\section{Selection Rules}\label[appendix]{app:provenance}

The rules that select $K$ and the public tables were fixed before the development runs they score, and all of them read development slices only.

The rule that sets $K$ scores each candidate by the per-request leakage of the D suite on six development slices, averaged over the key seeds. $K$ is the largest of 15{,}000, 25{,}000, 30{,}000 and 35{,}000 whose leakage is at most a third of the per-request permutation's on every slice. If no candidate meets this on every slice, $K$ is the candidate that meets it on the most slices, with ties going to the larger one. No candidate met it on all six slices, and $K = 15{,}000$ met it on the most.

For each slice, the ratio is the leakage of \ours{} divided by that of the permutation under the same table. The rule adopts one table per traffic domain if it brings WildChat, the highest-ratio development slice, to a ratio of at most one half and raises no other slice's ratio by more than 0.05. The domain tables met both conditions and lowered the ratio on every slice.

\noindent\textbf{Learned readers.} The LoRA readers of \Cref{sec:rotation} and the pilot readers of \Cref{app:results} adapt all linear layers, at rank 64 with scale 128 or rank 256 with scale 512, for one epoch at a learning rate of $2{\times}10^{-4}$, settings fixed in the pilot design.

\section{Further Related Work}
\label[appendix]{app:related}

\noindent\textbf{Cryptographic protocols.} PermLLM~\citep{permllm2024} and Centaur~\citep{centaur2025} speed up MPC with random permutations. Beyond the protocols cited in \Cref{sec:related}, BumbleBee~\citep{bumblebee2025} and PUMA~\citep{puma2025} are further MPC protocols for transformer inference, and NEXUS~\citep{nexus2025} makes HE inference of transformers non-interactive. On the TEE side, ObfuscaTune~\citep{obfuscatune2024} and TDX-LoRA~\citep{li2026tdxlora} use TEEs for model customization, and Talaria~\citep{talaria2026} combines a confidential VM with masked GPU outsourcing.

\noindent\textbf{Text sanitization and prompt obfuscation.} SanText~\citep{santext2021} and CusText~\citep{custext2023} replace words under differential privacy, InferDPT~\citep{inferdpt2025} sends a differentially private perturbation of the prompt to the remote model and extracts the answer with a local model, EmojiPrompt~\citep{emojiprompt2025} obfuscates with emojis, SharedRequest~\citep{sharedrequest2026} mixes requests with decoys, and split models~\citep{textobfuscator2023,splitdenoise2024} and NOIR~\citep{noir2026}, with its local randomized tokenizer, send embeddings but run part of the model on the client.

\noindent\textbf{The observer in practice.} TLS interception middleboxes are widespread. \citet{durumeric2017https} found that 4.0\% to 10.9\% of HTTPS connections at three vantage points were intercepted, often by middleboxes that weaken security. Anti-virus and parental-control products terminate TLS at a local proxy~\citep{decarnavalet2016killed}, and Kazakhstan had users trust a custom root certificate so that Kazakhtelecom could intercept traffic to 37 domains~\citep{raman2020kazakhstan}. Beyond interception, LLM routers and gateways hold the full plaintext: paid and free LLM API routers have plaintext access to every in-flight JSON payload~\citep{liu2026router}, and some commercial AI gateways silently substitute models or misreport billing~\citep{lin2026gatescope}. An LLM router holds the full interaction in plaintext, which AEGIS moves into an enclave~\citep{xie2026aegis}, shadow APIs persist in widely cited open-source projects~\citep{zhang2026shadowapi}, and a large router's own pipeline processes a sample of prompt content from users who opt in~\citep{aubakirova2026openrouter}. Logging and inspection add further exposure. Cloudflare's AI Gateway logs prompts by default~\citep{cloudflare2026aigatewaylogs}, Cloudflare's Firewall for AI analyzes prompts in real time on Workers AI~\citep{cloudflare2025firewallai}, and cloud providers offer full request and response logging~\citep{aws2026bedrocklogging,azure2026apimaigateway}. Proxies can log full request and response bodies~\citep{kong2026aiproxy,litellm2026logging}, and enterprise security products inspect prompts sent to generative AI apps~\citep{paloalto2026aiaccess,netskope2025genai}. One inline security cloud processed 536.5 billion AI and ML transactions from February to December 2024~\citep{zscaler2025aisecurity}, and of 3,074 internet-facing LiteLLM proxies, 294 accepted a default key or none~\citep{wiz2026litellm}. Providers keep their own logs: OpenAI retained content normally deleted within 30 days~\citep{openai2025nyt}. Side channels on encrypted LLM traffic, which our threat model scopes out, reconstruct 27\% of assistant responses and infer the topic of 53\% from token lengths~\citep{weiss2024keylogging}, classify topics and distinguish messages~\citep{carlini2024timing,soleimani2025wiretapping}, and fingerprint user queries through speculative decoding~\citep{wei2024speculation}. Such attacks reconstruct about 70\% of each conversation in medical and legal apps~\citep{zhang2025netecho} and classify prompt topics on 28 LLMs, often above 98\% AUPRC~\citep{mcdonald2025whisper}, with OpenAI, Mistral, Microsoft and xAI having deployed mitigations~\citep{microsoft2025whisperblog}. As related evidence that text leaks from what a model emits or receives, language-model embeddings reveal 50\% to 70\% of input words~\citep{song2020information}, disease sites at about 75\% accuracy from BERT embeddings~\citep{pan2020privacy}, or 92\% of 32-token inputs exactly from GTR embeddings~\citep{morris2023vec2text}. Inversion of LM outputs recovers text at token F1~77 and 23\% exact on LLaMA-7B~\citep{morris2024lminversion}, black-box output-to-prompt attacks need only the model's text responses~\citep{zhang2024output2prompt}, and a generative decoder reconstructs whole sequences from sentence embeddings~\citep{li2023geia}.

\noindent\textbf{Vocabulary obfuscation.} SentinelLMs~\citep{sentinellm2024} permuted the vocabulary and fine-tuned on encoder models, ObfusLM~\citep{obfuslm2025} permuted token ids and fine-tuned encoder and decoder models, AloePri~\citep{aloepri2026} and TWIST~\citep{twist2026} wrote permutations into weights without fine-tuning, Equivariant Encryption~\citep{equivariantenc2025} applied exact equivariant transforms, and AlienLM~\citep{alienlm2026} fine-tuned the whole model for a full-vocabulary permutation. LLMs read non-canonical tokenizations well~\citep{zheng2025broken} and can be pre-trained on ciphered text~\citep{cryptollm2025}. The closest rotation idea is a per-block KV-cache permutation~\citep{shadowcache2025}, which rotates a different object than the token stream.

\noindent\textbf{Attacks on vocabulary obfuscation.} Vocabulary matching broke permuted hidden states, with token sharding as a defense~\citep{hiddennomore2025}, obfuscated embeddings were inverted~\citep{emnlp2024inversion,deepinvert2026}, and secret embedding rotations keep inversion low but need architecture changes~\citep{privsym2026}. \citet{yi2026shuffling} achieve 100\% token-multiset recovery on GPU against KV-Cloak, sequence permutations and PermLLM across nine models on 3,000 WildChat prompts, finding that refreshing per-epoch secrets interrupts transfer.

\noindent\textbf{Privacy-preserving inference.} OSNIP~\citep{osnip2026} injects keyed client-side noise into the semantic null space of embeddings, so the perturbed representation is nearly orthogonal to the original but preserves its meaning. PPFT~\citep{ppft2026} sends noised, pooled prompt embeddings from a jointly trained client encoder instead of text, requiring training on both sides. LLM-Redactor~\citep{llmredactor2026} implements eight request-privacy techniques and evaluates the four practical ones on a benchmark of API requests, finding that no single technique dominates.

\noindent\textbf{Leakage-abuse attacks and frequency smoothing.} Inference attacks on deterministically encrypted databases recover plaintext from frequencies and auxiliary data. \citet{naveed2015inference} recovered attributes of most records at most hospitals from order-preserving (OPE) and deterministic (DTE) encryption. \citet{grubbs2017ore} recovered first names, last names and birthdates from order-preserving and order-revealing encryption using public auxiliary data, and also gave the first attack against frequency-hiding OPE~\citep{kerschbaum2015fhope}. Encrypted keyword search was broken by weighted graph matching that recovered hundreds of common keywords from real email and chat~\citep{pouliot2016shadow}, and by attacks on multi-key searchable encryption~\citep{grubbs2016mylar}. \citet{kellaris2016generic} gave generic reconstruction attacks for range queries using about $N^4$ queries on a domain of size $N$, later improved to $N \log N + O(N)$ for dense data~\citep{lacharite2018range}. Correlated multi-column attacks on order-revealing encryption exposed leakage on non-uniform data beyond what the security theorems predict~\citep{durak2016ore}, and an analytically optimal multinomial attack on property-revealing encryption, extended to infer semantically secure columns, was shown on medical and census data~\citep{bindschaedler2018tao}. Leakage-abuse attacks further exploit access patterns and result counts in searchable encryption~\citep{cash2015leakage}. Frequency-smoothing encryption counters the frequency attacks on deterministic encryption with homophonic encoding~\citep{lacharite2018fse}, the closest prior use of homophones against frequency analysis, and Pancake~\citep{grubbs2020pancake} smooths the access frequencies of encrypted data stores.

\noindent\textbf{Homophonic coding theory.} Variable-length homophonic coding turns any symbol distribution into a stream of equiprobable symbols~\citep{gunther1988homophonic}, and homophonic coding whose output is uniform and independent yields a strongly ideal cipher in the sense of Shannon~\citep{shannon1949,jendal1989homophonic}.

\noindent\textbf{Learned decipherment.} The HMM decipherers of \citet{knight2006} are trained by expectation maximization. Neural language models improve beam-search decipherment of homophonic substitution ciphers~\citep{kambhatla2018neural}, and end-to-end sequence-to-sequence models solve simple substitution ciphers without first identifying the plaintext language~\citep{aldarrab2021seq2seq}.

\section{Scope and Limitations}\label[appendix]{app:scope}

\ours{} complements encryption to the endpoint, the right tool where the endpoint decrypts. Activations and key-value (KV) caches equal those of the plaintext model (\Cref{prop:compile}) and can be protected by TEEs~\citep{chrapek2025} and KV-cache obfuscation~\citep{shadowcache2025}. Observers are passive, integrity is a separate goal, and the reported leakage is what our attacks recover from the pattern that \Cref{thm:leakage} names, a lower bound on what the strongest observer recovers. Injected text would place known plaintext where the observer chooses, which raises look-up (\Cref{cor:perrequest}). Per-request keys need adapter serving that installs an index map with each request~\citep{sheng2024slora,chen2024punica}. Per-turn keys leak more as a conversation grows (\Cref{app:results}), so per-request keys suit single-turn traffic, and all our corpora are English.

\noindent\textbf{Deployment.} \ours{} needs an endpoint that loads client-supplied token tables and samples from them, and it fits three kinds of endpoint. A self-hosted or dedicated open-weight server runs the compiled tables directly, as our serving system does (\Cref{tab:x19}). A managed service that imports a customized model~\citep{bedrockcmi2026} holds one key per user, rotated by importing the model again. A multi-adapter server~\citep{sheng2024slora,chen2024punica} would hold one key per request once it installs an index map with each request, a small extension of the per-request routing it already performs. A closed endpoint that accepts only text and serves a fixed proprietary model cannot load the tables, so \ours{} does not apply there. The serving conditions of \Cref{ass:resp} are ordinary sampler settings: sampling at temperature~1 with no top-$p$, top-$k$ or min-$p$ truncation, no repetition or presence penalty, no returned log-probabilities, no stop strings or logit biases that read codes, and sampling seeds that stay on the server. Our serving system meets all of them at once.

\noindent\textbf{Relation to TEEs and black-box protocols.} Confidential inference in trusted execution environments~\citep{chrapek2025,azureci2024,xie2026aegis} hides requests from the host itself, which \ours{} does not attempt, but it needs TEE-capable hardware at the endpoint and trust in its vendor, and it adds the overheads that \citet{chrapek2025} measure. The two compose: compiled tables can run inside an enclave, and the ciphertext then protects the path to it. Black-box protocols keep the hosted model unchanged and protect the prompt on the client, by private rewriting~\citep{inferdpt2025}, local differential privacy with client-side denoising~\citep{splitdenoise2024} or generative obfuscation~\citep{emojiprompt2025}. They need a client-side model or extra client computation and trade utility for privacy, as the sanitizers of \Cref{tab:main} do, while \ours{} moves all of its work into the endpoint's token tables and leaves the client only a table look-up.

\end{document}